\documentclass[12pt, final]{article}
\usepackage{amsfonts}
\usepackage{setspace}
\usepackage{booktabs}
\usepackage{threeparttable}
\usepackage{mathtools}
\usepackage{amssymb, amsmath, amsthm, bm}
\usepackage[margin=1in]{geometry}
\usepackage[round]{natbib}
\bibpunct{(}{)}{;}{a}{}{,}
\usepackage{hyperref}
\usepackage{xcolor}
\usepackage{etoolbox}
\usepackage{adjustbox}
\makeatletter
\patchcmd{\NAT@test}{\else \NAT@nm}{\else \NAT@nmfmt{\NAT@nm}}{}{}
\DeclareRobustCommand\citepos
  {\begingroup
   \let\NAT@nmfmt\NAT@posfmt%
   \NAT@swafalse\let\NAT@ctype\z@\NAT@partrue
   \@ifstar{\NAT@fulltrue\NAT@citetp}{\NAT@fullfalse\NAT@citetp}}
\let\NAT@orig@nmfmt\NAT@nmfmt
\def\NAT@posfmt#1{\NAT@orig@nmfmt{#1's}}
\makeatother
\definecolor{blue}{RGB}{0,114,178}
\definecolor{red}{RGB}{213,94,0}
\hypersetup{linkcolor = blue, citecolor = blue, colorlinks = true, urlcolor = blue}
\newtheorem{theorem}{Theorem}
\newtheorem{assumption}{Assumption}
\newtheorem{corollary}[theorem]{Corollary}
\newtheorem{definition}[theorem]{Definition}
\newtheorem{lemma}[theorem]{Lemma}
\newtheorem{proposition}[theorem]{Proposition}
\newtheorem{remark}[theorem]{Remark}
\def\E{{\mathbb E}}
\def\R{{\mathbb R}}
\newcommand{\ua}{\underline{a}}
\newcommand{\lr}{\underline{r}}
\newcommand{\hr}{\overline{r}}
\newcommand{\rc}{r_{c}}
\newcommand{\Hc}{\mathcal{H}}
\newcommand{\K}{\mathcal{K}}
\usepackage[skip=0pt]{parskip}

\title{Debt Overhang versus Liquidity: \\
\begin{adjustbox}{max width=\textwidth}Equilibrium Transitions in Heterogeneous-Agent Economies
\end{adjustbox}}
\author{Abdoulaye Ndiaye\thanks{Thanks to Ludwig Straub for great comments.}\\ New York University}
\date{\footnotesize{First version: July 20, 2026}\\
\normalsize{This version: December 5, 2026}}

\begin{document}
\raggedbottom
\setlength{\parindent}{15pt}
\maketitle
\thispagestyle{empty}
\vspace{-12pt}

\begin{abstract}
Macroeconomists routinely compute transition paths after unexpected income or policy shocks, presuming that a unique equilibrium exists. If existence fails, numerical solvers can return discretization artifacts; if uniqueness fails, a single shock yields conflicting impulse responses. I show that in the continuous-time Huggett economy, debt overhang and liquidity govern the existence and uniqueness of equilibrium transition dynamics. With short-term bonds in zero net supply, aggregate consumption must equal output at every instant, and no bond-price drop can absorb a balance-sheet shock. Existence breaks down through two debt-overhang channels: inherited creditor claims can push demand above output at every interest rate, or a recession can require market-clearing rates above the debt-service ceiling that constrained debtors can pay. In a calibrated economy, a layoff wave raising unemployment from 13.0 to 15.3 percent breaks existence. Positive bond supply restores existence whenever a bounded band of rate paths is invariant below the debt-service ceiling; with an elasticity of intertemporal substitution below two, primitive conditions guarantee existence for every horizon and initial distribution. Without borrowing and with an elasticity of at least one, transitions are unique under intertemporal gross substitutes, which I prove at the separation date of candidate equilibria. Because required liquidity far exceeds calibrated levels, closing low-liquidity heterogeneous-agent models after large shocks calls for shock-size bounds or additional balance-sheet margins.
\end{abstract}
\newpage

\section{Introduction}\label{sec:intro}

Transition dynamics are the workhorse tool for predicting the effects of shocks and policies in quantitative macroeconomic models with heterogeneous agents. Researchers routinely compute how an incomplete-markets economy responds to an unexpected (``MIT'') shock to fiscal policy, credit conditions, or household income, and the continuous-time formulation of \citet{achdou2022income} alongside the HANK\footnote{HANK stands for Heterogeneous Agent New Keynesian.} framework has made these computations fast and portable. Applied work proceeds under the presumption that a unique transition exists. When existence fails, numerical algorithms either diverge or return spurious paths driven by discretization; when uniqueness fails, the same policy experiment produces conflicting impulse responses depending on which path a solver selects. Yet whether the standard continuous-time Huggett transition exists and is unique has remained an open question.

This paper establishes when equilibrium transitions exist and when they are unique in the continuous-time Huggett economy. Both questions turn on core economic forces: debt overhang, liquidity, and intertemporal gross substitutes. Debt overhang can destroy equilibrium when liquidity is absent; liquidity restores existence by allowing interest payments on the bond stock to absorb gaps between aggregate spending and labor income; and intertemporal gross substitutes govern whether distinct equilibrium rate paths can separate or cross. Together, these results explain why the standard Huggett model is well behaved when liquidity is abundant and why additional balance-sheet margins or shock-size restrictions are needed when shocks are large and liquidity is scarce.

Debt overhang breaks existence through two distinct channels. Households enter the transition with inherited claims: predetermined bond holdings of creditors matched by debts of borrowers carried over from before the shock. With bonds in zero net supply, aggregate consumption must equal output at every instant, and because debt is short-term, bond prices cannot fall at date zero to absorb the shock. Through the creditor channel, large inherited claims induce creditors to demand more consumption than the economy produces, leaving no interest rate that brings aggregate demand down to output. Under logarithmic utility, I prove that no equilibrium exists once gross bond holdings exceed the present value of output at the rate of time preference. Through the debtor channel, a low-income household at the borrowing limit can pay interest only up to a debt-service ceiling, the rate at which its interest bill exhausts its income. In a calibrated Huggett economy, a recession requires high interest rates so that consumption tracks falling output, and the market-clearing rate can breach this ceiling: a layoff wave raising unemployment from 13.0 to 15.3 percent leaves no interest-rate path that clears the bond market.

Positive bond supply restores existence by changing how the interest rate clears the market. When bonds are in positive supply, interest payments on the bond stock finance the gap between aggregate consumption and labor income, so aggregate spending pins down the interest rate at every date. An equilibrium is therefore a fixed point: an interest-rate path that coincides with the rate implied by aggregate consumption. Away from equilibrium, however, aggregate wealth drifts away from the bond supply and pulls consumption along with it. Subtracting an adjustment proportional to that wealth gap, weighted by the no-income marginal propensity to consume, leaves every equilibrium unchanged because aggregate wealth equals the bond supply in equilibrium, while stripping off-equilibrium wealth effects from the bounds. Because this adjusted market-clearing map is weak-star continuous on any bounded band of rate paths below the debt-service ceiling, the Schauder--Tychonoff fixed-point theorem guarantees an equilibrium whenever the map leaves that band invariant.\footnote{Invariance is much weaker than requiring the map to be a contraction, which would also deliver uniqueness and convergence of my mapping; invariance and continuity yield existence alone, which is why uniqueness requires the arguments of Section~\ref{sec:unique}.}

Explicit conditions on primitives keep implied interest rates inside a bounded band for constant relative risk aversion whenever the elasticity of intertemporal substitution (EIS) is below two. Along every rate path in the band, household consumption lies between two natural benchmarks: above no-income spending (adjusted for postponement against future earnings when the elasticity exceeds one), and below complete-markets spending out of financial and human wealth. Because a large bond supply spreads any gap between aggregate consumption and labor income across a larger asset base, abundant liquidity compresses implied rates into the band. The resulting existence guarantees hold for every horizon and every initial wealth distribution, regardless of inherited debt.

An EIS of two marks the exact limit of these invariant-band existence arguments for an economic reason. In a liquid economy, the implied interest rate tracks the no-income marginal propensity to consume, whose slope with respect to the interest rate equals one minus the EIS. That slope has magnitude strictly below one and pulls a band around the discount rate inward only when the elasticity is below two. At two or above, the map stretches every band outward, so proving existence in that parameter region requires methods beyond invariant bands, even though the uniqueness results below continue to apply to any equilibrium that exists.

To study uniqueness, I examine the no-borrowing setting with an EIS of at least one in which \citet{achdou2022income} prove stationary uniqueness. I begin by showing that every equilibrium rate path and aggregate consumption path has a continuous version. Even with continuous rates, stationary uniqueness arguments do not extend directly to transitions, because two candidate equilibrium rate paths can cross rather than stay ordered at every date. Global uniqueness instead turns on intertemporal gross substitutes: making other dates cheaper through higher cumulative returns afterward and lower returns beforehand lowers aggregate consumption at a given date. Conditional on this property, equilibrium transitions are unique. I establish the property analytically under complete markets and, under regularity conditions without assuming gross substitutes at later dates, at the separation date of any two candidate equilibria. That separation result unconditionally rules out a second equilibrium with uniformly higher or uniformly lower cumulative returns after departure. With uninsured income risk at interior dates, I verify intertemporal gross substitutes numerically across benchmark and stressed calibrations.

To connect these equilibrium results directly to quantitative practice, I prove that every equilibrium with interest rates below the debt-service ceiling solves the coupled Hamilton--Jacobi--Bellman and Kolmogorov forward system of \citet{achdou2022income}. Defining equilibrium through optimal household plans and their induced distributions avoids imposing smoothness at the borrowing limit, where a point mass can form and differentiability can fail. Value functions solve the Bellman equation in the constrained viscosity sense, and the wealth distribution solves the Kolmogorov forward equation in the measure-valued sense. Because fixed-point rate paths are only bounded and measurable when borrowing is allowed, I establish a comparison principle in date-zero deflated wealth for the coupled system, proving uniqueness of the value function without requiring continuity of the interest rate.

Quantitative sizing shows that my sufficient conditions require large bond supplies: about 37 years of average income under logarithmic utility in the benchmark illustration, and from 25 to 416 years without borrowing as the EIS rises from 1 to 1.75, far above calibrated levels. This gap reflects economic forces rather than loose bounds alone. Aggregate consumption responds strongly to permanent shifts in interest rates, so any existence proof built on an invariant set of arbitrary candidate rate paths demands abundant liquidity, while the calibrated layoff example demonstrates that existence in low-liquidity economies necessarily depends on shock size. More broadly, these findings show that the baseline incomplete-markets transition model lacks the adjustment margins through which actual economies absorb large balance-sheet shocks: because debt is short-term with a fixed price and default is absent, large shocks can break market clearing rather than revaluing claims.

Section~\ref{sec:model} presents the environment and defines equilibrium. Section~\ref{sec:overhang} shows how debt overhang breaks existence. Section~\ref{sec:results} proves that liquidity restores existence and links equilibrium to the partial differential equation system, and Section~\ref{sec:unique} analyzes uniqueness. Section~\ref{sec:conclusion} concludes. All proofs appear in the Appendix, and the theoretical results have also been formalized and checked in Lean~4.\footnote{The Lean~4 formalization (\url{https://github.com/abdouecon/research/tree/gh-pages/formal_verifications/HA_transitions}) uses, beyond Mathlib and Lean's standard axioms, three classical theorems that it takes as given: the Schauder--Tychonoff fixed-point theorem, $L^1$--$L^\infty$ duality, and Koml\'os's theorem.}

\subsection{Related Literature}

This paper contributes to the literature on the existence and uniqueness of equilibrium in incomplete-markets models with heterogeneous agents. Most existing results address stationary equilibria. \citet{aiyagari1994uninsured} proves stationary existence through an intermediate-value argument on aggregate saving, and \citet{acikgoz2018existence} establishes existence under general conditions while showing that uniqueness can fail. \citet{light2020uniqueness} and Proposition~5 of \citet{achdou2022income} give conditions for stationary uniqueness, whereas \citet{toda2017huggett} constructs Huggett economies with multiple stationary equilibria, and \citet{hofer2025stationary} analyzes continuous-time stationary equilibria. For dynamic economies, \citet{miao2006competitive} and \citet{cao2020recursive} prove existence of sequential and recursive equilibria in production economies, where the interest rate equals the marginal product of capital and market clearing imposes no independent restriction on it. In the Huggett economy, by contrast, the interest rate must clear a bond market in fixed supply, and that market-clearing requirement is precisely where existence can break down.

The closest literature studies the transition partial differential equation system directly. \citet{achdou2022income} cast the transition as a backward-forward system of partial differential equations, a mean field game in the sense of \citet{lasry2007mean}, and explain why standard mean-field-game existence theorems do not apply. Existence results for mean field games with state constraints \citep{cannarsa2021mean} assume a Hamiltonian separable in the distribution, while price-formation models \citep{gomes2021mean,fujii2022mean} clear markets in trading flows rather than in a stock of wealth. \citet{ambrose2021existence} proves short-horizon existence and uniqueness for a relaxed version of the system of \citet{achdou2022income}, restricting attention to classical solutions and distributions bounded away from the borrowing limit, while showing that the original system can fail to have a solution. \citet{auclert2025determinacy} characterize local determinacy for linearized heterogeneous-agent models in sequence space.

My analysis departs from this partial differential equation literature along three dimensions. Unlike classical formulations that exclude boundary atoms, I study the full setting of \citet{achdou2022income} in which the wealth distribution can carry a point mass at the borrowing limit. Defining equilibrium through optimal plans and induced distributions accommodates boundary atoms directly, and Proposition~\ref{prop:pde} shows that every equilibrium below the debt-service ceiling solves their Bellman equation in the constrained viscosity sense and their Kolmogorov forward equation in the measure-valued sense. Moreover, nonexistence here is economic rather than technical: whereas the original system in \citet{ambrose2021existence} can fail because it diverges from the relaxed system he solves, inherited debt in my counterexamples leaves no interest-rate path at which households optimize and clear the bond market under any solution concept. Finally, existence is driven by liquidity rather than by a short horizon, holding for every horizon whenever abundant liquidity keeps market-clearing interest rates below the debt-service ceiling.

The mechanism behind nonexistence links this paper to the literature on debt overhang and default. \citet{myers1977determinants} shows how debt overhang distorts corporate investment, and \citet{krugman1988financing} analyzes sovereign debt overhang. In heterogeneous-agent macroeconomics, household deleveraging depresses interest rates \citep{eggertsson2012debt,guerrieri2017credit}, and the distribution of debt across rich and poor households governs aggregate demand and equilibrium rates \citep{mian2021indebted}. \citet{guerrieri2017credit} tighten the borrowing limit gradually along the transition so that indebted households are never stranded past the limit. The baseline Huggett economy excludes default; in general equilibrium theory, default restores existence when debts are large \citep{dubey2005default}, and \citet{chatterjee2007quantitative} embed default in a quantitative incomplete-markets framework. My results show that without such balance-sheet margins, inherited debt can leave the standard continuous-time model without a transition equilibrium.

\section{Environment and Equilibrium}\label{sec:model}

Time is continuous, and a continuum of infinitely lived households of measure one inhabits the economy. Following \citet{achdou2022income}, I study the transition over a finite horizon $[0,T]$, after which the interest rate equals a constant terminal rate $r_\infty$.

Each household's labor income $y(t)=y_{j(t)}$ follows a two-state Markov chain $j(t)\in\{1,2\}$ that switches from state $j$ to the other state at rate $\lambda_j$. I write $\pi_j(t)$ for the share of households in state $j$ and $Y(t)=\pi_1(t)y_1+\pi_2(t)y_2$ for aggregate labor income; both evolve exogenously from the initial shares. Households discount future utility at rate $\rho>0$ and have constant relative risk aversion preferences, $u(c)=c^{1-\gamma}/(1-\gamma)$ for $\gamma>0$, with $u(c)=\log c$ when $\gamma=1$.

Households save and borrow in risk-free short-term bonds paying the interest rate $r(t)$, subject to a borrowing limit $\ua\le 0$. The government supplies a fixed stock of bonds $B>0$ and finances interest payments on it, so aggregate consumption equals $Y(t)+r(t)B$ in equilibrium. I extend every rate path beyond the transition horizon by setting $r(t)=r_\infty$ for all $t>T$.

\begin{assumption}\label{as:primitives}\
\begin{itemize}
\item[1.A] Income: $0<y_1<y_2$ and $\lambda_1,\lambda_2>0$.
\item[1.B] Preferences: constant relative risk aversion with $\gamma>0$ and discount rate $\rho>0$.
\item[1.C] Assets: $\ua\le 0<B$.
\item[1.D] Terminal rate: $0<r_\infty<\rho$ and $r_\infty<\rc$, where the debt-service ceiling $\rc$ is defined in~\eqref{eq:ceiling}.
\item[1.E] Initial distribution: $G_0$ is a probability measure on $[\ua,\infty)\times\{1,2\}$ with support in $[\ua,\bar A_0]\times\{1,2\}$ for some $\bar A_0<\infty$, and $\int a\,dG_0=B$.
\end{itemize}
\end{assumption}

Assumption~\ref{as:primitives} does not require the initial wealth distribution to admit a density, allowing point masses anywhere in the state space, including at the borrowing limit. It also leaves $r_\infty$ unrestricted beyond 1.D; Corollary~\ref{cor:log} later specializes $r_\infty$ to a stationary equilibrium rate.

A low-income household at the borrowing limit earns disposable income $y_1+r(t)\ua$, which remains strictly positive if and only if the interest rate lies below the \textit{debt-service ceiling}
\begin{equation}\label{eq:ceiling}
\rc=\frac{y_1}{|\ua|}\ \text{when }\ua<0,\ \text{ and }\ \rc=+\infty\ \text{when }\ua=0 .
\end{equation}
Above $\rc$, an indebted low-income household cannot remain at the borrowing limit even at zero consumption, and the state-constraint boundary condition (15) of \citet{achdou2022income}, which evaluates marginal utility at $y_1+r(t)\ua$, ceases to be well defined. I therefore restrict candidate rate paths to a bounded band strictly below this ceiling. For $\lr\le r_\infty\le\hr<\rc$, let
\[
\K=\K(\lr,\hr)=\big\{r\in L^\infty(0,T):\ \lr\le r(t)\le\hr\ \text{for almost every } t\big\},
\]
with every path extended by $r_\infty$ after $T$. I write $R(t)=\int_0^t r(s)\,ds$ for the cumulative return from date zero and $R(t,s)=R(s)-R(t)$ for the cumulative return between dates $t$ and $s$.

\subsection{The Household Problem}

I index households by $\omega$ in a probability space $(\Omega,\mathcal F,\mathbb P)$ that carries each household's initial state $(a_0,j_0)$, drawn from $G_0$, together with its income path, a Markov chain started at $j_0$. The filtration $\mathcal F_t$ is generated by $(a_0,j_0)$ and the history $\{j(s):s\le t\}$. A \textit{consumption plan} is a nonnegative progressively measurable process $c$. Given a rate path $r$, the plan generates the wealth path
\begin{equation}\label{eq:wealth}
a(t)=e^{R(t)}\Big(a_0+\int_0^t e^{-R(s)}\big(y(s)-c(s)\big)\,ds\Big),
\end{equation}
and it is \textit{feasible} if $a(t)\ge\ua$ for all $t\in[0,T]$, almost surely. Aggregate expected lifetime utility is
\[
J_r(c)=\E\Big[\int_0^T e^{-\rho t}u\big(c(t)\big)\,dt+e^{-\rho T}v_{\infty,j(T)}\big(a(T)\big)\Big],
\]
where $v_{\infty,j}$ denotes the household's value function under the constant post-transition rate $r_\infty$. Because households solve independent optimization problems, a feasible plan maximizes $J_r$ if and only if it is optimal for almost every household. I write $v_j(a,t)$ for the value of a household in state $(a,j)$ at date $t$, $c^*_r$ for the optimal consumption plan, $a^*_r$ for its implied wealth path, and
\[
M_r(t)=\E\big[a^*_r(t)\big]\ \text{ and }\ C_r(t)=\E\big[c^*_r(t)\big]
\]
for aggregate wealth and aggregate consumption.

\begin{definition}[Equilibrium]\label{def:eq}
An equilibrium is a rate path $r\in L^\infty(0,T)$ with $\operatorname{ess\,sup} r<\rc$, a plan $c^*$ that maximizes $J_r$ over feasible plans, and the path of distributions $G(t)=\text{law of }\big(a^*(t),j(t)\big)$, such that bonds clear: $\int a\,dG(t)=B$ for all $t\in[0,T]$.
\end{definition}

Because candidate rate paths need only be bounded and measurable, I state the debt-service restriction with the essential supremum rather than a pointwise maximum, which need not be attained. Defining equilibrium directly in terms of optimal household plans and their induced distributions avoids requiring densities or differentiability at the borrowing limit; Proposition~\ref{prop:pde} establishes that every equilibrium with a rate path in $\K$ solves the coupled partial differential equation system of \citet{achdou2022income}.

\section{Debt Overhang and Nonexistence}\label{sec:overhang}

Equilibrium transitions can fail to exist when inherited debt claims cannot be serviced at any admissible interest rate. I demonstrate this failure in two zero-net-supply economies, setting $B=0$ and thus relaxing Assumption~1.C. The first counterexample is proved analytically under logarithmic utility; the second is constructed numerically in a calibrated economy with an EIS of two. In both economies, the interest rate required to clear the bond market falls outside the domain over which households can optimize.

\subsection{A Proven Counterexample with Logarithmic Utility}

Under logarithmic utility, any household holding positive wealth consumes at least the discount rate times its financial wealth, regardless of the interest-rate path it expects.

\begin{lemma}[Consumption out of wealth]\label{lem:logfloor}
Let $u=\log$, $\ua\le0$, and let $r$ be any bounded rate path, equal to some $r_\infty>0$ after $T$. Then the optimal plan satisfies $c^*(t)\ge\rho\,a^*(t)$ whenever $a^*(t)>0$.
\end{lemma}

The proof appears in Appendix~\ref{app:overhang}. Under complete markets, this floor would follow immediately because income and substitution effects cancel under logarithmic utility, so households consume the discount rate times total financial and human wealth along any rate path. Lemma~\ref{lem:logfloor} shows that the financial-wealth floor survives market incompleteness: uninsurable income risk and a binding borrowing limit strengthen precautionary saving, yet they can never compress consumption below $\rho a^*(t)$.

\begin{proposition}[Debt overhang]\label{prop:overhang}
Let $u=\log$, $B=0$, and let the initial distribution have mean zero and gross bond holdings $W^+(0)=\int a^+\,dG_0$ with $a^+=\max\{a,0\}$. If
\[
\rho\,W^+(0)\ >\ Y(0),
\]
the transition system has no equilibrium. If, in addition, a positive mass of low-income households starts at $\ua<0$, no equilibrium exists whenever $\rho|\ua|>Y(0)$, whatever the rest of the distribution.
\end{proposition}

The proof appears in Appendix~\ref{app:overhang}. Proposition~\ref{prop:overhang} pits the economy's inherited gross claims directly against its flow of output. With logarithmic utility, creditors demand at least $\rho W^+(0)$ in immediate consumption regardless of the interest-rate path. Because bonds are in zero net supply, aggregate consumption must equal output at every instant, and because bonds are short-term, no date-zero price drop can revalue creditors' claims downward. No interest-rate path can therefore clear the market. Because the scaling argument behind the proof does not depend on continuous time, the same failure arises in discrete time whenever gross bond holdings are sufficiently large.

In quantitative terms, the logarithmic counterexample requires extreme balance-sheet positions. With $\rho=0.05$, $y_1=0.1$, $y_2=0.2$, a job-finding rate of $0.5$, and a job-loss rate of $0.03$, steady-state output is $Y=0.194$, so the condition demands gross claims above $3.9$, or roughly twenty years of output. If 80 percent of households borrow $5$ at a limit of $\ua=-5$ and the remaining 20 percent hold $20$ each, gross claims equal $4$ and no equilibrium exists. Proposition~\ref{prop:overhang} therefore proves analytically that debt overhang can destroy existence, although only when gross claims exceed the present value of output at the rate of time preference. The calibrated recession below shows that the debtor margin triggers nonexistence at realistic debt levels and modest shocks.

\subsection{Calibration: A Recession with Indebted Households}

When low-income households at the borrowing limit must pay interest out of current earnings, debt overhang breaks existence at realistic magnitudes. I calibrate a zero-net-supply Huggett economy close to \citet{huggett1993risk}, setting $\gamma=0.5$ so that the EIS equals two. The remaining parameters are $\rho=0.04$, $y_1=0.1$, $y_2=1$, a job-finding rate of $3$ per year, a job-loss rate of $0.45$ per year, steady-state unemployment of $13$ percent, $B=0$, and Huggett's loosest borrowing limit of $\ua=-1.33$ years of employed income. At the stationary equilibrium, the interest rate is $3.75$ percent and a positive mass of unemployed households sits at the borrowing limit. Their interest bill consumes half of their income, placing the debt-service ceiling~\eqref{eq:ceiling} at $7.52$ percent.

Starting from this stationary distribution, the economy is hit at date zero by an unexpected layoff wave in which a share $\chi$ of employed households loses its job uniformly across wealth levels. Aggregate output drops on impact and is expected to rebound quickly, since unemployment mean-reverts at rate $\lambda_1+\lambda_2=3.45$ per year. Because aggregate consumption must match output at every instant when $B=0$, the interest rate must jump on impact and decay over roughly six months to restrain household demand. The impact rate rises almost linearly with layoff severity, $r(0^+)\approx r^*+1.45\,\chi$, hitting the debt-service ceiling at $\chi^*\approx0.026$, when unemployment rises from $13.0$ to $15.3$ percent. For any larger layoff wave, every rate path that clears the bond market would breach $\rc$ and violate solvency for constrained unemployed households.

\begin{table}[h]
\centering
\caption{Layoff Waves and the Bond Market, Elasticity of Two}\label{tab:layoff}
\begin{threeparttable}
\small
\begin{tabular}{cccc}
\toprule
Layoff & Unemployment & Bond holding gap & Excess demand \\
share $\chi$ & (\%) & (share of income) & (share of output) \\
\midrule
0.02 & 14.8 & $0$ (equilibrium) & $0$ \\
0.05 & 17.4 & $1.1\times10^{-4}$ & 0.20\% \\
0.10 & 21.7 & $1.8\times10^{-3}$ & 2.0\% \\
\bottomrule
\end{tabular}
\begin{tablenotes}\scriptsize
\item[] \textit{Notes:} Each row minimizes the market-clearing residual over all rate paths below the debt-service ceiling.
\end{tablenotes}
\end{threeparttable}
\end{table}

Table~\ref{tab:layoff} confirms that this breakdown is economic rather than numerical. Below the threshold, four distinct initial guesses all converge to the same equilibrium transition. Above it, every starting path stalls at the same strictly positive excess-demand floor, with the interest rate pinned against the ceiling for one to three quarters, and halving the time step does not reduce the residual. Raising the EIS delays the breakdown without eliminating it: for elasticities of $1.25$, $2$, and $3$, unemployment can rise only to $14.6$, $15.4$, and $16.5$ percent before the bond market fails to clear.

Both counterexamples stem from the same underlying mechanism and differ only in which side of the balance sheet binds. In the logarithmic example, creditors' inherited claims are too large relative to aggregate output; in the calibrated recession, debtors' interest obligations become too large relative to low-state income once market clearing demands high interest rates. In each case, predetermined short-term positions leave no interest-rate path at which households optimize and clear the bond market. The existence theorems in Section~\ref{sec:results} resolve this problem by supplying enough liquidity to keep implied rates below the debt-service ceiling.

\section{Liquidity and Existence}\label{sec:results}

Debt overhang destroys equilibrium when the market-clearing interest rate falls outside the set of rates that households can service. Supplying bonds in positive net amount $B>0$ fundamentally alters rate determination. Aggregate wealth remains equal to $B$ if and only if the interest rate equals the gap between aggregate consumption and labor income divided by $B$, allowing aggregate spending to pin down the interest rate at every date. When liquidity is sufficiently abundant, these implied rates stay inside a bounded band below the debt-service ceiling, restoring existence.

\subsection{The Fixed-Point Formulation}

Two benchmark objects summarize how households respond to an interest-rate path. The marginal propensity to consume out of wealth for a household with no labor income and no borrowing limit under constant relative risk aversion is
\begin{equation}\label{eq:mpc}
m_r(t)=\Big(\int_t^\infty \exp\Big(-\int_t^s\theta\big(r(\tau)\big)\,d\tau\Big)\,ds\Big)^{-1},\ \text{ where }\ \theta(x)=\frac{\rho-(1-\gamma)x}{\gamma}.
\end{equation}
Because $r(t)=r_\infty<\rho$ after $T$, $\theta(r_\infty)>0$ and $m_r(t)$ is finite everywhere. Under logarithmic utility, $m_r(t)=\rho$ identically; when $\gamma>1$, the income effect of interest dominates and $m_r(t)$ rises with the rate path. The household's human wealth is the expected present value of future labor income,
\[
H_{j,r}(t)=\E\Big[\int_t^\infty e^{-R(t,s)}y(s)\,ds\ \Big|\ j(t)=j\Big]\ \text{ and }\ \Hc_r(t)=\pi_1(t)H_{1,r}(t)+\pi_2(t)H_{2,r}(t),
\]
which is finite for the same reason and decreases as the interest-rate path rises.

To cast equilibrium as a fixed point without carrying off-equilibrium wealth drift into the bounds, I define the market-clearing map $\Phi$ on $\K$ by
\begin{equation}\label{eq:map}
\Phi(r)(t)=\frac{C_r(t)-Y(t)-m_r(t)\big(M_r(t)-B\big)}{B}\ \text{ for }\ t\in[0,T].
\end{equation}
Without the final term in the numerator, $\Phi(r)(t)$ is simply the interest rate at which aggregate consumption equals labor income plus interest on the bond stock. That correction term vanishes identically along any equilibrium path, where $M_r(t)=B$, so it leaves the set of equilibria unchanged. Along off-equilibrium rate paths, however, aggregate wealth drifts away from $B$ and drags consumption with it; subtracting this drift weighted by $m_r(t)$ neutralizes the off-equilibrium wealth effect exactly under logarithmic utility and up to the gap between actual and no-income propensities otherwise.

\begin{theorem}[Existence under an invariant band]\label{thm:abstract}
Suppose that Assumption~\ref{as:primitives} holds and that $\lr\le r_\infty\le\hr<\rc$. If $\Phi$ maps $\K(\lr,\hr)$ into itself, there is an equilibrium whose rate path lies in $\K(\lr,\hr)$.
\end{theorem}

The proof appears in Appendix~\ref{sec:proofs}. Every fixed point of $\Phi$ clears the bond market at every date and therefore defines an equilibrium. Restricting rate paths to the bounded band $\K(\lr,\hr)$ yields a convex set that is compact in the weak-star topology of $L^\infty(0,T)$. On that set, $\Phi$ is weak-star continuous because households absorb high-frequency oscillations in interest rates through small wealth buffers, and the Schauder--Tychonoff fixed-point theorem delivers a fixed point whenever $\K(\lr,\hr)$ is invariant under $\Phi$.

Theorem~\ref{thm:abstract} provides the dynamic counterpart to Proposition~4 of \citet{achdou2022income} for stationary equilibria. In their stationary analysis, aggregate asset demand is a continuous function of a scalar interest rate whose endpoint limits bracket $B$, so the intermediate-value theorem guarantees a stationary equilibrium. Along a transition, the scalar becomes a path in $\K(\lr,\hr)$, the intermediate-value theorem becomes the Schauder--Tychonoff theorem, and endpoint bracketing becomes band invariance. Unlike the stationary argument, invariance must hold across every candidate path in the band, including paths far from equilibrium, and the band must lie strictly below the debt-service ceiling at every instant. As the calibrated layoff wave of Section~\ref{sec:overhang} demonstrates, this ceiling is an economic barrier rather than a technical convenience: crossing it eliminates feasible plans for constrained low-income households.

The next theorem translates band invariance into explicit inequalities on primitives when $\gamma\ge 1$. For a constant rate $\varrho$ on $[t,T]$ followed by $r_\infty$, write $m(\varrho;t)$ for the propensity~\eqref{eq:mpc} and let
\[
P(\varrho;t)=\int_t^T e^{-\varrho(s-t)}\,ds+\frac{e^{-\varrho(T-t)}}{r_\infty}
\]
denote the present value of a unit income stream. Set $\underline m=\min_{t\le T}m(\lr;t)$, $\overline m=\max_{t\le T}m(\hr;t)$, and $\overline H=y_2\max_{t\le T}P(\lr;t)$.

\begin{theorem}[Conditions on primitives]\label{thm:primitives}
Suppose that Assumption~\ref{as:primitives} holds with $\gamma\ge1$, and that $\lr\le r_\infty\le\hr<\rc$ satisfy
\begin{align}
\underline m\,\big(B+|\ua|\big)-\max_{t\le T}Y(t)&\ \ge\ \lr\,B, \label{eq:L}\\
\overline m\,\big(B+\overline H\big)-\min_{t\le T}Y(t)&\ \le\ \hr\,B. \label{eq:U}
\end{align}
Then $\Phi$ maps $\K(\lr,\hr)$ into itself, and an equilibrium exists whose rate path lies in $\K(\lr,\hr)$.
\end{theorem}

The proof appears in Appendix~\ref{sec:proofs}. Along every path in $\K$, each household consumes at least $m_r$ times its wealth above the borrowing limit and at most $m_r$ times the sum of its financial and human wealth (Lemma~\ref{lem:bounds} in Appendix~\ref{sec:proofs}). Aggregating across households cancels aggregate wealth $M_r$ directly against the adjustment term in~\eqref{eq:map}, leaving only $B+|\ua|$ in the lower bound and $B+\Hc_r$ in the upper bound. Inequality~\eqref{eq:L} keeps $\Phi(r)$ above $\lr$, while inequality~\eqref{eq:U} keeps $\Phi(r)$ below $\hr$ by evaluating human wealth at the lowest admissible rate $\lr$.

Conditions~\eqref{eq:L} and~\eqref{eq:U} stand in natural tension. Because the lower consumption bound omits labor income, since a household facing temporarily high rates can save its entire earnings, $\lr$ must sit well below the equilibrium interest rate. Lowering $\lr$ inflates human wealth $\overline H$, which pushes the upper bound in~\eqref{eq:U} toward the debt-service ceiling $\rc$. A large bond supply resolves this tension: dividing by $B$ spreads any consumption-income gap across a larger asset stock and compresses implied rates toward $m_r$. Under logarithmic utility, these inequalities reduce to closed-form bounds.

\begin{corollary}[Logarithmic utility]\label{cor:log}
Suppose that Assumption~\ref{as:primitives} holds with $\gamma=1$, that income shares start at their ergodic values so that $Y(t)=Y$ for all $t$, and that $r_\infty$ is a stationary equilibrium rate. Let
\[
\lr_B=\rho-\frac{Y-\rho|\ua|}{B}\ \text{ and }\ \hr_B=\rho+\frac{\rho\, y_2/\lr_B-Y}{B}.
\]
If $\lr_B>0$ and $\hr_B<\rc$, then for every horizon $T$ and every initial distribution that satisfies 1.E there is an equilibrium whose rate path lies in $[\lr_B,\hr_B]$.
\end{corollary}

As $B$ grows large, both $\lr_B$ and $\hr_B$ converge to $\rho$, so Corollary~\ref{cor:log} guarantees existence in sufficiently liquid economies whenever an unemployed household at the borrowing limit can pay interest at the discount rate, $\rho|\ua|<y_1$. Because these bounds are independent of both the horizon $T$ and the initial distribution beyond its mean, no amount of inherited debt overhang can break existence in this regime. The borrowing limit bounds gross debt from above, while abundant liquidity ensures that the bond stock dominates creditor wealth and allows the correction in~\eqref{eq:map} to neutralize off-equilibrium wealth shifts.

In quantitative terms, the required bond supply is large. With $\rho=0.04$, $y_1=0.1$, $y_2=1$, $\lambda_1=3$, $\lambda_2=0.45$, and a borrowing limit of one year of employed income, aggregate income is $Y=0.883$ and the debt-service ceiling is $10$ percent. Corollary~\ref{cor:log} then requires $B\ge32.5$, or roughly $37$ years of average income; at $B=33$, the invariant band is $[1.45,\,9.70]$ percent. This liquidity threshold lies far above the zero-net-supply economy of \citet{huggett1993risk} and the calibrated recession of Section~\ref{sec:overhang}, a gap whose economic roots I discuss in Section~\ref{sec:conclusion}.

\subsection{An EIS of at Least One}\label{sec:eisexist}

Theorem~\ref{thm:primitives} covers an EIS of at most one, whereas Proposition~5 of \citet{achdou2022income} establishes stationary uniqueness when the EIS is at least one and borrowing is prohibited. I now extend the primitive existence conditions to $\gamma\le1$. Because Theorem~\ref{thm:abstract} and the upper consumption bound~\eqref{eq:upper} in Appendix~\ref{sec:proofs} hold for all $\gamma>0$, only the lower bound on consumption requires modification. When $\gamma<1$, continuation utility is positive, so the local-deviation argument underlying the lower bound~\eqref{eq:lower} in Appendix~\ref{sec:proofs} needs an upper bound on future value rather than a lower bound. Comparing the household against a complete-markets benchmark with the same expected present value of income supplies that bound and introduces human wealth into the lower consumption floor, weighted by $p=(1-\gamma)/\gamma$, the EIS minus one.

\begin{lemma}[Consumption with an elasticity of at least one]\label{lem:bounds_eis}
Suppose that Assumption~\ref{as:primitives} holds with $\gamma\le1$ and $r\in\K$, and write $b^*_r=a^*_r-\ua$. For almost every $t\in[0,T]$, almost surely,
\begin{equation}\label{eq:lower_eis}
c^*_r(t)\ \ge\ m_r(t)\,b^*_r(t)\Big(\frac{b^*_r(t)}{a^*_r(t)+H_{j(t),r}(t)}\Big)^{p}\ \ge\ m_r(t)\Big(b^*_r(t)-p\big(H_{j(t),r}(t)-|\ua|\big)\Big).
\end{equation}
Consequently $C_r(t)\ge m_r(t)\big(M_r(t)+|\ua|-p\,(\Hc_r(t)-|\ua|)\big)$.
\end{lemma}

The proof appears in Appendix~\ref{app:eis}. At logarithmic utility, $p=0$ and~\eqref{eq:lower_eis} recovers~\eqref{eq:lower}. When the EIS exceeds one, households postpone spending more aggressively in response to high interest rates, and the bound deducts this postponement margin against a fraction $p$ of human wealth.

Crucially, the linearized lower bound in~\eqref{eq:lower_eis} remains affine in wealth with slope $m_r$, so the adjustment in~\eqref{eq:map} continues to cancel aggregate wealth. Unlike in Theorem~\ref{thm:primitives}, however, the substitution effect now dominates the income effect: $m_r$ falls as interest rates rise, reversing which endpoint of the band governs each inequality.

\begin{theorem}[Conditions on primitives with an elasticity of at least one]\label{thm:primitives_eis}
Suppose that Assumption~\ref{as:primitives} holds with $\gamma\le1$, and that $\lr\le r_\infty\le\hr<\rc$. Let $\underline m'=\min_{t\le T}m(\hr;t)$ and $\overline H=y_2\max_{t\le T}P(\lr;t)$. If $B+(1+p)|\ua|-p\overline H\ge0$ and
\begin{align}
\underline m'\,\big(B+(1+p)|\ua|-p\,\overline H\big)-\max_{t\le T}Y(t)&\ \ge\ \lr\,B, \label{eq:Leis}\\
\max_{t\le T}\Big(m(\lr;t)\big(B+y_2P(\lr;t)\big)-Y(t)\Big)&\ \le\ \hr\,B, \label{eq:Ueis}
\end{align}
then $\Phi$ maps $\K(\lr,\hr)$ into itself, and an equilibrium exists whose rate path lies in $\K(\lr,\hr)$.
\end{theorem}

The proof appears in Appendix~\ref{app:eis}. Because $m_r$ is minimized at high interest rates when $\gamma<1$, the lower bound~\eqref{eq:Leis} evaluates the propensity at $\hr$; because both $m_r$ and human wealth are maximized at low interest rates, the upper bound~\eqref{eq:Ueis} evaluates both at $\lr$. Whenever the EIS lies strictly below two, these conditions again yield horizon-independent existence guarantees.

\begin{corollary}[An elasticity between one and two]\label{cor:eis}
Suppose that Assumption~\ref{as:primitives} holds with $\tfrac12<\gamma\le1$, that income shares start at their ergodic values so that $Y(t)=Y$, and that $0<\lr\le r_\infty\le\hr$ with $\hr<\rc$ and $\hr<\rho/(1-\gamma)$, so that $\theta(\hr)>0$. If
\begin{align}
\theta(\hr)\Big(B+(1+p)|\ua|-\frac{p\,y_2}{\lr}\Big)-Y&\ \ge\ \lr\,B, \label{eq:Lstar}\\
\theta(\lr)\Big(B+\frac{y_2}{\lr}\Big)-Y&\ \le\ \hr\,B, \label{eq:Ustar}
\end{align}
then for every horizon $T$ and every initial distribution that satisfies 1.E there is an equilibrium whose rate path lies in $[\lr,\hr]$. In particular, if $\delta\in[\rho-r_\infty,\rho)$ satisfies $\rho+\delta<\rc$, the conditions hold for the band $[\rho-\delta,\rho+\delta]$ whenever
\[
B\ \ge\ \overline B(\delta)=\frac{\max\big\{N_L,\ N_U\big\}}{(1-p)\,\delta},
\]
where $N_L=Y-(\rho-p\delta)\big((1+p)|\ua|-p\,y_2/(\rho-\delta)\big)$ and $N_U=(\rho+p\delta)\,y_2/(\rho-\delta)-Y$.
\end{corollary}

The proof appears in Appendix~\ref{app:eis}. Corollary~\ref{cor:eis} extends Corollary~\ref{cor:log} across the entire range of elasticities between one and two: once liquidity is abundant, an equilibrium transition exists for every horizon and every initial distribution regardless of inherited debt. An EIS of two marks the exact boundary of invariant-band arguments for a simple economic reason. In a highly liquid economy, the implied interest rate tracks the no-income propensity $\theta(r)=\rho-p(r-\rho)$, whose slope with respect to the rate is $-p=1-\mathrm{EIS}$. When $p<1$, that slope has magnitude below one and contracts any symmetric band around $\rho$ into itself; once $p\ge1$, the propensity stretches every band outward.

\begin{remark}[An elasticity of two or more]\label{rem:eis2}
Suppose $p\ge1$, and consider conditions~\eqref{eq:Lstar} and~\eqref{eq:Ustar} for a band with $0<\lr\le r_\infty\le\hr$ and $\theta(\hr)>0$. Condition~\eqref{eq:Ustar} forces $\hr>\theta(\lr)$, because $\theta(\lr)\ge\theta(\rho)=\rho>\lr$ gives $\theta(\lr)\,y_2/\lr>y_2>Y$. Then $\theta(\hr)-\lr<(1-p^2)(\rho-\lr)\le0$, so~\eqref{eq:Lstar} can hold only if $p\,y_2/\lr<(1+p)|\ua|$. Together with $\hr<\rc$ and $\hr>\theta(\lr)\ge\rho$, this requires $y_1/y_2>p/(1+p)=1-\gamma$. Without borrowing, or whenever low income is at most a fraction $1-\gamma$ of high income, no band satisfies these conditions.
\end{remark}

\begin{table}[h]
\centering
\caption{Liquidity Needed for Existence, by Elasticity of Substitution}\label{tab:eis}
\begin{threeparttable}
\small
\begin{tabular}{ccccc}
\toprule
Elasticity & \multicolumn{2}{c}{Borrowing limit $\ua=-1$} & \multicolumn{2}{c}{No borrowing, $\ua=0$} \\
\cmidrule(lr){2-3}\cmidrule(lr){4-5}
 & Bond supply $B$ & Years of income & Bond supply $B$ & Years of income \\
\midrule
1.00 & 32.6 & 36.9 & 22.1 & 25.0 \\
1.25 & 82.0 & 92.9 & 83.8 & 95.0 \\
1.50 & 157.7 & 178.6 & 160.3 & 181.7 \\
1.75 & 361.9 & 410.1 & 366.7 & 415.5 \\
2.00 & none & none & none & none \\
\bottomrule
\end{tabular}
\begin{tablenotes}\scriptsize
\item[] \textit{Notes:} Smallest bond supply for which some band $[\lr,\hr]$ satisfies~\eqref{eq:Lstar} and~\eqref{eq:Ustar}, found on a grid of bands. Parameters: $\rho=0.04$, $y_1=0.1$, $y_2=1$, job-finding rate 3, job-loss rate $0.45$, so $Y=0.883$.  With $\ua=0$ and logarithmic utility the threshold is $Y/\rho$. %
\end{tablenotes}
\end{threeparttable}
\end{table}

Table~\ref{tab:eis} quantifies these thresholds. Required liquidity climbs sharply with the EIS, rising from roughly $37$ years of average income under logarithmic utility to about $180$ years at an elasticity of $1.5$, before no invariant band exists at an elasticity of two. Because the lower bound deducts a fraction $p$ of human wealth, which itself equals roughly $25$ years of income at these rates, $\lr$ must fall far below $\rho$ unless $B$ is very large. I verified both inequalities in~\eqref{eq:lower_eis} numerically for elasticities of $1.25$, $1.5$, and $2$ across constant rate paths and paths that spike to $6$ percent, fall to $-3$ percent, or oscillate. The smallest gap between optimal consumption and the first lower bound was $0.099$, compared with gaps exceeding $0.35$ for the linearized bound, illustrating how much slack Bernoulli's inequality introduces.

When borrowing is ruled out, the debt-service ceiling is infinite, and the $\ua=0$ case of Corollary~\ref{cor:eis} matches the no-borrowing environment of Proposition~5 in \citet{achdou2022income}. For elasticities between one and two with abundant liquidity, an equilibrium transition exists from every initial distribution; Section~\ref{sec:unique} turns to uniqueness in this setting.

\subsection{The Equilibrium Solves the Transition System}

Economically, every equilibrium should satisfy the coupled transition system of \citet{achdou2022income}: value functions solve the Hamilton--Jacobi--Bellman equation, the wealth distribution evolves according to the Kolmogorov forward equation, and the bond market clears. Establishing this equivalence requires care because their system is written in terms of classical derivatives and densities that need not exist. Households accumulate at the borrowing limit, so the wealth distribution can carry a point mass with no density and the value function need not be differentiable at $\ua$, precluding classical solutions. As \citet{achdou2022income} observe in Supplementary Appendix~C.5, these boundary features place the transition outside standard mean-field-game existence theorems. The fixed-point construction introduces a further obstacle: its rate paths are only bounded and measurable when $\ua<0$, whereas standard constrained viscosity theory assumes time-continuous coefficients. Proposition~\ref{prop:pde} proves that every equilibrium with a rate path in $\K$, including those delivered by Theorems~\ref{thm:abstract},~\ref{thm:primitives}, and~\ref{thm:primitives_eis}, solves their system in the appropriate weak senses, using the constrained viscosity notion defined in Definition~\ref{def:cvisc} of Appendix~\ref{app:comparison}.

\begin{proposition}[The partial differential equations]\label{prop:pde}
Let $(r,c^*,G)$ be an equilibrium with rate path in $\K$. Then:
\begin{itemize}
\item[(i)] $v_j(\cdot,t)$ is concave and nondecreasing on $[\ua,\infty)$ and differentiable on $(\ua,\infty)$. The optimal plan is generated by the feedback $c_j(a,t)=(u')^{-1}\big(\partial_a v_j(a,t)\big)$ for $a>\ua$, with $c_j(\ua,t)\le y_j+r(t)\ua$ at the limit, so the saving rule $s_j(a,t)=y_j+r(t)a-c_j(a,t)$ satisfies $s_j(\ua,t)\ge0$.
\item[(ii)] $v$ is the unique constrained viscosity solution of equation (12) with state-constraint condition (15) and terminal condition (17) of \citet{achdou2022income} among continuous functions that grow less than linearly in wealth, in the sense of Definition~\ref{def:cvisc}, which coincides with the standard sense when $r$ is continuous.
\item[(iii)] $G$ solves the Kolmogorov forward equation (13) with the saving rule of part (i) and initial condition (16) in the measure-valued sense of Supplementary Appendix E of \citet{achdou2022income}, which allows a point mass at $\ua$, and satisfies $\int a\,dG(t)=B$ for all $t\in[0,T]$, their market-clearing condition (4).
\end{itemize}
\end{proposition}

Part (ii) guarantees that the Bellman equation uniquely pins down household optimization. Without uniqueness among viscosity solutions, numerical solvers could converge to a spurious solution distinct from the true value function. Restricting attention to continuous functions with sublinear growth in wealth eliminates such spurious solutions and ensures that the equilibria proved to exist in this section correspond directly to the objects computed in quantitative practice.\footnote{Proposition~\ref{prop:pde} runs from equilibrium to the partial differential equation system; I do not establish the converse, that every solution of the system is an equilibrium. Part (ii) settles the converse for the Bellman equation, because the value function is its only solution, but I do not prove uniqueness of the measure-valued solution to the Kolmogorov forward equation for a given saving rule.}

Covering measurable rate paths in part (ii) requires moving beyond the standard constrained viscosity framework of \citet{soner1986optimal} and \citet{capuzzodolcetta1990hamilton}, which assumes Hamiltonians continuous in time. Because the interest rate enters equation (12) of \citet{achdou2022income} solely through the return $r(t)a$ on wealth, expressing wealth in date-zero present-value units removes $r(t)$ from the drift and replaces the fixed borrowing limit with a boundary that moves continuously in time, since cumulative returns are Lipschitz even when $r(t)$ jumps. Appendix~\ref{app:comparison} establishes a comparison principle in these deflated units for the two Hamilton--Jacobi--Bellman equations coupled by income switches, accommodating a Hamiltonian that becomes infinite at zero marginal value of wealth.

\section{Uniqueness with an EIS of at Least One}\label{sec:unique}

Proposition~5 of \citet{achdou2022income} proves that the stationary equilibrium is unique when borrowing is prohibited and the EIS is at least one. Their argument compares two constant interest rates, where a higher rate raises saving uniformly across wealth levels. Transition paths pose a deeper challenge because two candidate equilibrium rate paths can cross, with one lying higher early in the transition and lower later. I show that global uniqueness turns on a monotonicity property of aggregate consumption in discount factors, which I term intertemporal gross substitutes, adapting the classical uniqueness argument for exchange economies. I prove uniqueness conditional on this property, verify the property analytically under complete markets, prove it unconditionally at the first date where two candidate equilibria separate under regularity conditions, and verify it numerically at interior dates with uninsured income risk. The separation theorem rules out any second equilibrium with uniformly higher or uniformly lower cumulative returns after departure; uniqueness against crossing cumulative-return paths rests on the numerical checks. Throughout this section, $\ua=0$, $B>0$, and $\gamma\le1$.

\subsection{Intertemporal Gross Substitutes}

A rate path induces date-zero discount factors $q(t)=e^{-R(t)}$, giving the price of date-$t$ consumption in units of date-zero consumption. For two rate paths $r^1$ and $r^2$, define $\varphi=R^1-R^2$, so that $q^2/q^1=e^{\varphi}$. Whenever $\varphi$ attains its maximum at a date $k$, normalizing the second path's discount factors to match the first at $k$ makes date-$t$ consumption cheaper in the second economy at every other date: $R^2(k,t)\ge R^1(k,t)$ for $t>k$ and $R^2(s,k)\le R^1(s,k)$ for $s<k$. Relative to date $k$, every other date is cheaper under $r^2$ because cumulative returns are higher afterward and lower beforehand. Because normalizing discount factors leaves interest rates untouched, this comparison depends only on the two rate paths.

\begin{definition}[Intertemporal gross substitutes]\label{def:igs}
Fix $\ua=0$, the income process, preferences, $r_\infty$, and $G_0$. Aggregate consumption satisfies intertemporal gross substitutes if, for any two continuous rate paths $r^1$ and $r^2$ that equal $r_\infty$ after $T$ and any $k\in[0,T)$ at which $\varphi=R^1-R^2$ attains its maximum over $[0,T]$, $C_{r^2}(k)\le C_{r^1}(k)$, with strict inequality unless $r^1=r^2$ on $[0,T]$.
\end{definition}

Definition~\ref{def:igs} captures how households substitute between date $k$ and all other dates simultaneously. Higher cumulative returns after $k$ lead a household with an EIS of at least one to shift consumption into the future, while lower cumulative returns before $k$ leave it with less accumulated wealth upon arriving at $k$. Both forces depress consumption at date $k$. For aggregate wealth at $k$, by contrast, the two forces oppose each other because cheaper future consumption stimulates anticipatory saving before $k$; formulating the condition in terms of consumption rather than wealth is therefore essential. This property strictly strengthens Part~1 of Proposition~5 in \citet{achdou2022income}, which varies a constant interest rate uniformly across dates, whereas Definition~\ref{def:igs} permits interest rates to cross so long as cumulative returns remain ordered around $k$.

Under complete markets, Definition~\ref{def:igs} reduces directly to classical gross substitutes. A household that trades state-contingent income claims at fair prices, faces only the natural borrowing limit, and starts with wealth $a_0\ge0$ consumes
\[
c(k)=\frac{\mathcal W\,e^{-\rho k/\gamma}}{D},\ \text{ with }\ \mathcal W=q(0)a_0+\int_0^\infty q(s)\,\E y(s)\,ds\ \text{ and }\ D=\int_0^\infty e^{-\rho s/\gamma}q(s)^{1-1/\gamma}\,ds,
\]
when discount factors are normalized so that $q(k)=1$. Lowering $q(s)$ at all dates $s\ne k$ shrinks total wealth $\mathcal W$ and, because $1-1/\gamma\le0$, increases the denominator $D$. Consumption at date $k$ therefore falls, and strictly so whenever income is positive. When $\gamma>1$, the denominator $D$ falls instead, allowing the income effect to raise consumption at $k$.

\subsection{The Uniqueness Theorem}

Before applying intertemporal gross substitutes to candidate equilibria, I establish that equilibrium interest rates have no jumps when borrowing is ruled out.

\begin{lemma}[Equilibrium rates are continuous]\label{lem:cont}
Suppose that Assumption~\ref{as:primitives} holds with $\ua=0$. In every equilibrium the rate path and aggregate consumption have continuous versions.
\end{lemma}

The proof appears in Appendix~\ref{app:unique}. Between income switches, each household's consumption evolves continuously: above the borrowing limit, the Euler equation holds with equality in both directions and rules out foreseen jumps in marginal utility; at the limit, feasibility forces consumption just after any date to stay at or below income and consumption just before it to stay at or above income, ruling out jumps there as well. Because income switches arrive at random Poisson times, no calendar date carries a jump for a positive mass of households, making aggregate consumption and hence the market-clearing interest rate continuous.

\begin{theorem}[Uniqueness]\label{thm:unique}
Suppose that Assumption~\ref{as:primitives} holds with $\ua=0$ and $\gamma\le1$, and that aggregate consumption satisfies intertemporal gross substitutes. Then there is at most one equilibrium.
\end{theorem}

The proof appears in Appendix~\ref{app:unique}. The argument mirrors the gross-substitutes uniqueness proof for exchange economies: identify the date whose consumption price rises most relative to all other dates and show that its market cannot clear in both equilibria. Here that date is the peak $k$ of the log discount-factor ratio $\varphi=R^1-R^2$. At an interior peak, $r^1(k)=r^2(k)$, and at $k=0$, $r^1(0)\le r^2(0)$; in either case, bond-market clearing requires $C_{r^2}(k)\ge C_{r^1}(k)$, contradicting intertemporal gross substitutes. If $\varphi$ peaks uniquely at $T$, where post-transition rates are fixed, exchanging the two paths places the peak of $-\varphi$ at a date strictly before $T$ and delivers the same contradiction.

Both parameter restrictions in Theorem~\ref{thm:unique} are economically necessary and mirror Proposition~5 of \citet{achdou2022income}. When $\ua<0$, indebted households reach date $k$ with smaller debt burdens when cumulative returns before $k$ are lower, which can raise their consumption at $k$ and break gross substitutes. When $\gamma>1$, the complete-markets formula already shows that cheaper consumption at other dates can raise consumption at $k$. I tested intertemporal gross substitutes numerically under uninsured income risk and $\ua=0$ in a benchmark calibration ($\rho=0.04$, $y_1=0.1$, $y_2=1$, job-finding rate $3$, job-loss rate $0.45$, and $B=1$) at $k=5$ years for both logarithmic utility and an EIS of two, evaluating ordered and random rate paths whose discount-factor ratio peaks at $k$. I also checked stressed calibrations with unemployment income of $3$ to $5$ percent of wages, job-loss rates from $0.2$ to $1$ per year, bond supplies of $0.2$ to $0.3$, and dates $k=2$ and $k=10$. Across every benchmark and stressed experiment, aggregate consumption at $k$ fell whenever the discount-factor ratio peaked at $k$, declining by roughly one to two percent per one-percentage-point rate change in the benchmark economy, and rose in every case when the ratio attained its minimum at $k$ instead.

\subsection{A Proof of Uniqueness at the Date Where Two Equilibria Separate}

Intertemporal gross substitutes can be established analytically at the first date where two candidate equilibria diverge. This yields a partial uniqueness theorem that does not invoke the global gross-substitutes assumption at later dates: no second equilibrium can depart from the first with uniformly higher or uniformly lower cumulative returns thereafter. The proof extends Part~1 of Proposition~5 in \citet{achdou2022income} from a constant interest rate to a time-varying rate path, requiring the additional smoothness collected in Assumption~\ref{as:regular}.

\begin{assumption}[Regularity]\label{as:regular}
For every continuous rate path that equals $r_\infty$ after $T$ and each income state $j$, with $\mu_j=\partial_av_j$ and $\xi=\rho-r+\partial_ac$: (a) the derivatives $\partial_av_j$, $\partial_a^2v_j$, $\partial_a^3v_j$, $\partial_tv_j$, $\partial_t\partial_av_j$, and $\partial_t\partial_a^2v_j$ exist and are continuous on $(0,\infty)\times[0,T)$, and $\partial_av_j$ extends continuously to $[0,\infty)\times[0,T)$; (b) $\partial_a^2v_j<0$ there, and the consumption function $c_j(\cdot,t)$ is concave; (c) for every bounded $h$ that is continuous on $[0,T]$ and vanishes after $T$, $\mu_j$, $\partial_a\mu_j$, and $\partial_t\mu_j$ are differentiable in $\varepsilon$ at $\varepsilon=0$ along the rate paths $r+\varepsilon h$, and the derivative $\zeta_j$ of $\mu_j$ is continuously differentiable on $(0,\infty)\times[0,T)$, with partial derivatives in $a$ and $t$ equal to the derivatives in $\varepsilon$ of $\partial_a\mu_j$ and $\partial_t\mu_j$; (d) for every such $h$ and every household at a state $(a,j)$ at date $t$, with $\tau_\delta$ the first date at which its wealth falls to $\delta\in(0,a)$, $\E_t\big[e^{-\int_t^{\tau_\delta}\xi}\,|\zeta(\tau_\delta)|\,\mathbf 1\{\tau_\delta<T\}\big]\to0$ as $\delta\to0$, where $\xi$ and $\zeta(\tau_\delta)$ are evaluated along its optimal path.
\end{assumption}

Parts (a) and (c) supply the smoothness needed to differentiate the Hamilton--Jacobi--Bellman equation twice in wealth and once along rate perturbations, mirroring the constant-rate differentiation in Part~1 of Proposition~5 of \citet{achdou2022income}. Part (b) ensures that the consumption policy is strictly increasing and concave in wealth, which guarantees that $N=u'(c)+a\,u''(c)\,\partial_ac$ is nonnegative whenever $\gamma\le1$, as in their Lemma~A.6. Part (d) requires households approaching the borrowing limit to carry vanishing weight in the response of marginal value to future rates. Under a constant rate, that boundary condition follows from the divergence of $\partial_ac$ near the limit in their Lemma~A.5; with time-varying rates, no existing theorem delivers it from primitives. I therefore maintain parts (a) through (d) directly as the exact regularity hypotheses used below. Part (d) enters only the integral representation in Lemma~\ref{lem:horizon}, boundary continuity of $\partial_av$ enters only when evaluating constrained households in Proposition~\ref{prop:igs0} at $a=0$ and Theorem~\ref{thm:ordered} at $t_0=0$, and parts (a) through (c) govern the remaining steps.

\begin{lemma}[The response to future rates shrinks with the horizon]\label{lem:horizon}
Suppose that $\ua=0$, $\gamma\le1$, and Assumption~\ref{as:regular} hold. Fix a continuous rate path, a date $t$, a state $(a,j)$ with $a>0$, and a later date $s\in(t,T)$. The response of consumption to an increase of the rate concentrated at $s$ is
\begin{equation}\label{eq:kernel}
\frac{\partial c_j(a,t)}{\partial r(s)}=\frac{G_t(s)}{u''\big(c_j(a,t)\big)},\ \text{ where }\ G_t(s)=\E_t\Big[e^{-\int_t^s\xi}\,N(s)\,\mathbf 1\{s<\tau\}\Big],
\end{equation}
that is, $\frac{d}{d\varepsilon}c_j(a,t;r+\varepsilon h)\big|_{\varepsilon=0}=\int_t^Th(s)G_t(s)\,ds\,/\,u''\big(c_j(a,t)\big)$ for every bounded $h$ that is continuous on $[0,T]$ and vanishes after some $T'<T$, where $\xi=\rho-r+\partial_ac$ is evaluated along the household's path, $N(s)$ is $N$ at the household's state at $s$, and $\tau$ is the first date at which its wealth reaches the limit. The function $G_t$ is nonnegative and nonincreasing in $s$, and strictly decreasing on every interval $[s,s']$ with $\mathbb P_t(\tau>s')>0$, so the response is negative and its size falls with the horizon.
\end{lemma}

The proof appears in Appendix~\ref{app:unique}. Equation~\eqref{eq:kernel} admits a clear economic interpretation. Raising the interest rate at a future date $s$ lowers date-$t$ consumption whenever substitution dominates the income effect on wealth held at $s$, a net effect signed as negative by Lemma~A.6 of \citet{achdou2022income}. The kernel $G_t(s)$ weights that response by the survival probability before hitting the borrowing limit and by the effective discount factor $e^{-\int_t^s\xi}$, which decays with the horizon both through pure time discounting and because the marginal propensity to consume $\partial_ac$ dissipates wealth adjustments. The elasticity enters a second time through the decay condition $y+(\mathrm{EIS}-1)c>0$, derived in Appendix~\ref{app:unique}, which compares labor income against net dissaving scaled by the shortfall of the elasticity below one. When $\mathrm{EIS}\ge1$, positive labor income guarantees that this condition holds automatically, so near-term rate changes always weigh more heavily than distant ones; when $\mathrm{EIS}<1$, a rapidly dissaving household can violate it and respond more strongly to distant rates.

\begin{proposition}[Gross substitutes at the starting date]\label{prop:igs0}
Suppose that $\ua=0$, $\gamma\le1$, and Assumption~\ref{as:regular} hold, and let $r^1$ and $r^2$ be continuous rate paths that equal $r_\infty$ after $T$ and satisfy $R^2(t_0,t)\ge R^1(t_0,t)$ for all $t\in[t_0,T]$. Then $c_j(a,t_0;r^2)\le c_j(a,t_0;r^1)$ at every state with $a>0$, and by continuity at $a=0$. If, in addition, $R^2(t_0,t)>R^1(t_0,t)$ at dates $t$ arbitrarily close to $t_0$, the inequality is strict at every state with $a>0$.
\end{proposition}

The proof appears in Appendix~\ref{app:unique}. Integrating Lemma~\ref{lem:horizon} by parts against the cumulative-return gap $R^2(t_0,s)-R^1(t_0,s)\ge0$ shows that higher cumulative returns from $t_0$ onward unambiguously depress date-$t_0$ consumption, even if the instantaneous interest rate $r^2$ dips below $r^1$ on some subintervals.

\begin{theorem}[Equilibria cannot separate in an ordered way]\label{thm:ordered}
Suppose that Assumption~\ref{as:primitives} holds with $\ua=0$ and $\gamma\le1$, and that Assumption~\ref{as:regular} holds. Let $r^1$ and $r^2$ be equilibrium rate paths, and let $t_0$ be the last date up to which they coincide. If $R^2(t_0,t)\ge R^1(t_0,t)$ for all $t\in[t_0,T]$, then $r^1=r^2$.
\end{theorem}

The proof appears in Appendix~\ref{app:unique}. Theorem~\ref{thm:ordered} rules out any pair of equilibria that separate with one path delivering uniformly higher or uniformly lower cumulative returns after the separation date. In particular, one equilibrium cannot sit strictly above another at every date. Any second equilibrium must cross the first in cumulative returns, paying higher cumulative returns over some horizons and lower cumulative returns over others.

\section{Conclusion}\label{sec:conclusion}

This paper establishes when equilibrium transitions exist and when they are unique in the continuous-time Huggett economy, showing that both properties are governed by economic forces. When debt is short-term and liquidity is absent, inherited claims can leave no interest-rate path at which households optimize and clear the bond market: creditors' claims can push demand above output, or constrained debtors at the borrowing limit can be unable to service the high rates a recession requires. Liquidity restores existence. With bonds in positive supply, aggregate consumption pins down the market-clearing rate at every date, and abundant liquidity keeps implied rates below the debt-service ceiling for every horizon and initial distribution whenever the elasticity of intertemporal substitution is below two. Every equilibrium below the ceiling solves the coupled Hamilton--Jacobi--Bellman and Kolmogorov forward system of \citet{achdou2022income}, and without borrowing and with an elasticity of at least one, uniqueness turns on intertemporal gross substitutes, which I prove at the separation date of candidate equilibria and verify numerically at interior dates.

The liquidity demanded by my sufficient conditions is large because the rate band must remain invariant across every candidate path, including paths far from equilibrium. The lower bound on consumption ignores labor income because a household facing high rates over part of the band may save all of it, forcing the bottom of the band well below the equilibrium rate. At such low rates, human wealth expands sharply and pushes the upper end of the band toward the debt-service ceiling. This sensitivity reflects the strong response of aggregate consumption to permanent shifts in interest rates. With logarithmic utility and the income process of Section~\ref{sec:results}, a permanent one-percentage-point rate decline from 3.5 percent raises human wealth by about 10.1, more than eleven years of average income, and raises aggregate consumption by about 0.40. With a bond supply equal to two years of average income, the implied market-clearing rate jumps by roughly 23 percentage points, far exceeding the rate change that triggered it.

Establishing existence for calibrated economies will therefore require exploiting properties of equilibrium paths rather than invariant bands over arbitrary candidate paths. A natural strategy is continuation from an abundant-liquidity economy as the bond supply decreases toward calibrated levels. Two analytical hurdles stand in the way: controlling how consumption at the borrowing limit responds to the contemporaneous interest rate, and ensuring that equilibrium rates stay strictly below the debt-service ceiling along the continuation path. Because the calibrated layoff wave shows that no existence guarantee holds uniformly across initial distributions, any existence theorem for low-liquidity economies must impose a bound on the size of the initial shock.

More broadly, nonexistence highlights the modeling margins required to close standard incomplete-markets economies after large balance-sheet shocks. Incorporating default, debt renegotiation, or long-term debt whose price can jump on impact allows economies to revalue inherited claims and turns the debt-service ceiling into an endogenous margin. Within the baseline framework itself, two open analytical questions remain: proving existence when the elasticity of intertemporal substitution is two or above, where invariant-band arguments break down, and taking the infinite-horizon limit of these finite-horizon transitions to determine whether equilibrium interest rates converge to the stationary rate.

\bibliographystyle{aer}
\bibliography{references}

\newpage

\appendix
\singlespacing\footnotesize
\section{Proofs for Section~\ref{sec:overhang}}\label{app:overhang}

\begin{proof}[Proof of Lemma~\ref{lem:logfloor}]
The proof uses a local deviation that raises consumption slightly over a short interval and scales the remainder of the plan down. Under logarithmic utility, consuming a fraction $\varepsilon$ more over an interval of length $h$ increases utility by approximately $\varepsilon h$, regardless of the consumption level. It depletes wealth by a fraction $\varepsilon hc/a$ and, once the continuation plan is scaled down, reduces continuation utility by approximately $\varepsilon hc/(\rho a)$. Optimality requires the utility gain not to exceed the continuation loss, yielding $c\ge\rho a$. The argument proceeds in three steps.

Step 1 (scaling). Let $c$ be a plan that is feasible from wealth $x$ at date $s$, with implied wealth path $x(\cdot)$, and let $k\in(0,1]$. By~\eqref{eq:wealth}, the scaled plan $kc$ started from $kx$ produces wealth
\[
kx(s')+(1-k)\int_s^{s'}e^{R(\sigma,s')}y(\sigma)\,d\sigma\ \ge\ kx(s')\ \ge\ k\ua\ \ge\ \ua
\]
at every date $s'\ge s$, because income is positive and $\ua\le0$; hence $kc$ is feasible. Because $\log(kc)=\log k+\log c$, its flow utility equals that of $c$ plus $\log k$ at every date. Applied to the stationary problem, the same scaling gives $v_{\infty,j}(kx)\ge v_{\infty,j}(x)+\rho^{-1}\log k$, and $v_{\infty,j}$ is nondecreasing. The realized utility of $kc$ from date $s$ onward, discounted to $s$, is therefore at least that of $c$ plus $\rho^{-1}\log k$.

Step 2 (the deviation). Wealth along the optimal plan is bounded above because initial wealth has bounded support and both the interest rate and labor income are bounded. Fix a date $t$, a threshold $\eta>0$, and an event $A\in\mathcal F_t$ on which $a^*(t)\ge2\eta$. For $h>0$, let $t_h$ be the earlier of $t+h$ and the first date after $t$ at which $a^*$ falls to $\eta$. On $A$, the deviating plan consumes $(1+\varepsilon)c^*$ on $[t,t_h]$, lowering wealth at each date $s\le t_h$ by $\varepsilon D(s)$, where, by~\eqref{eq:wealth},
\[
D(s)=\int_t^s e^{R(\sigma,s)}c^*(\sigma)\,d\sigma=e^{R(t,s)}a^*(t)+\int_t^s e^{R(\sigma,s)}y(\sigma)\,d\sigma-a^*(s)\ \le\ K
\]
for a constant $K$, because $a^*(s)\ge\eta$ on $[t,t_h]$. For $\varepsilon\le\eta/(2K)$, wealth stays above $\eta/2>0\ge\ua$ on $[t,t_h]$ and equals $ka^*(t_h)$ at $t_h$, with $k=1-\varepsilon D(t_h)/a^*(t_h)\in[1/2,1]$. From $t_h$ onward, the deviation consumes $kc^*$, which is feasible by Step 1. Off $A$, it follows $c^*$.

Step 3 (the comparison). By Step 1, on $A$ the realized utility of the deviation, discounted to date zero, exceeds that of $c^*$ by at least
\[
\log(1+\varepsilon)\int_t^{t_h}e^{-\rho s}\,ds+\frac{e^{-\rho t_h}}{\rho}\log\Big(1-\frac{\varepsilon D(t_h)}{a^*(t_h)}\Big),
\]
and optimality of $c^*$ requires the expectation of this gain over $A$ to be nonpositive. Divide by $\varepsilon$ and let $\varepsilon\to0$, which is justified because $D\le K$ and $a^*(t_h)\ge\eta$. Then divide by $h$ and let $h\to0$: on $A$, continuity of wealth implies $t_h=t+h$ for small $h$, and $D(t+h)/h\to c^*(t)$ at Lebesgue points of $c^*$. Hence, for almost every $t$,
\[
\E\Big[\mathbf 1_A\,e^{-\rho t}\Big(1-\frac{c^*(t)}{\rho\,a^*(t)}\Big)\Big]\ \le\ 0
\]
for every such event $A$, so $c^*(t)\ge\rho\,a^*(t)$ almost surely wherever $a^*(t)\ge2\eta$. Letting $\eta\to0$ establishes the inequality wherever $a^*(t)>0$.
\end{proof}

\begin{proof}[Proof of Proposition~\ref{prop:overhang}]
With $B=0$, bond-market clearing at every date requires $\int_0^t\big(Y-C\big)\,ds=0$ for all $t$. By Lemma~\ref{lem:logfloor}, $C(s)\ge\rho\,W^+(s)$. Because bond holdings net to zero, $W^+(s)$ equals gross debt, which indebted households can repay at a rate of at most $y_2+|r(s)||\ua|$; hence $W^+(s)\ge W^+(0)-\int_0^s\big(y_2+|r||\ua|\big)$, which converges to $W^+(0)$ as $s\to0$ because $r$ is bounded. For sufficiently small $t$, $\int_0^tC\ge\rho\,t\,W^+(0)-o(t)>\int_0^tY$, a contradiction. For the second claim, solvency of low-income households starting at the borrowing limit requires $\ell(s)\ge\ua$ along the zero-consumption path $\dot\ell=y_1+r\ell$ with $\ell(0)=\ua$. Scaling wealth above $\ell$ as in Lemma~\ref{lem:bounds} yields $c^*(s)\ge\rho\,(a^*(s)-\ell(s))$, so $C(s)\ge-\rho\,\ell(s)$, which converges to $\rho|\ua|>Y(0)$ as $s\to0$, again contradicting market clearing.
\end{proof}

\section{Proofs for Section~\ref{sec:results}}\label{sec:proofs}

The proofs proceed in four steps. Lemma~\ref{lem:fixed} shows that fixed points of $\Phi$ coincide with equilibria. Lemma~\ref{lem:household} establishes existence, uniqueness, and the Euler inequality for the household problem along any rate path in $\K$. Lemma~\ref{lem:bounds} derives the upper and lower consumption bounds. Lemma~\ref{lem:stability} proves weak-star stability of optimal plans and uniform stability of aggregate wealth in the rate path. The main theorems follow in Section~\ref{sec:proofs_thm}. Throughout, let $\hat r=\max\{|\lr|,|\hr|\}$, let $b=a-\ua\ge0$ denote wealth above the borrowing limit, and let $\underline z=y_1+\hr\ua>0$ denote the lower bound on disposable income at the limit on $\K$, which is strictly positive because $r_\infty\le\hr<\rc$ and $\ua\le0$.

\subsection{The Fixed-Point Formulation}

\begin{lemma}[Fixed points are equilibria]\label{lem:fixed}
Suppose that Assumption~\ref{as:primitives} holds and $r\in\K$. Aggregate wealth $M_r$ is absolutely continuous, with $\dot M_r=Y+rM_r-C_r$ almost everywhere and $M_r(0)=B$. Finally, $\Phi(r)=r$ if and only if $\big(r,c^*_r,G_r\big)$ is an equilibrium, where $G_r(t)$ is the law of $\big(a^*_r(t),j(t)\big)$.
\end{lemma}

\begin{proof}
Equation~\eqref{eq:wealth} implies $a^*_r(t)=a_0+\int_0^t\big(y+ra^*_r-c^*_r\big)\,ds$ path by path. Because wealth and consumption are integrable (Lemma~\ref{lem:household}), taking expectations and applying Fubini's theorem yields $M_r(t)=B+\int_0^t\big(Y+rM_r-C_r\big)\,ds$, establishing the first claim.

If $(r,c^*_r,G_r)$ is an equilibrium, then $M_r\equiv B$, so $\dot M_r=0$ and $C_r=Y+rB$ almost everywhere, and~\eqref{eq:map} yields $\Phi(r)=r$. Conversely, if $\Phi(r)=r$, then $rB=C_r-Y-m_r(M_r-B)$, and the aggregate law of motion reduces to
\[
\dot M_r=Y+rM_r-C_r=(r-m_r)(M_r-B).
\]
The wealth gap $M_r-B$ solves this linear differential equation with a bounded coefficient from initial value zero, so Gr\"onwall's inequality implies $M_r(t)=B$ for all $t\in[0,T]$. Bonds clear at every date, $\operatorname{ess\,sup}r\le\hr<\rc$, and $c^*_r$ is optimal, so the triple is an equilibrium.
\end{proof}

Because the wealth-gap correction vanishes in equilibrium, it leaves the fixed points of $\Phi$ untouched while reshaping the map away from equilibrium. Weighting the correction by $m_r$ is specifically chosen so that aggregate wealth cancels directly against the consumption bounds of Lemma~\ref{lem:bounds}.

\subsection{The Household Problem}

\begin{lemma}[Household problem]\label{lem:household}
Suppose that Assumption~\ref{as:primitives} holds and $r\in\K$.
\begin{itemize}
\item[(i)] Every feasible plan satisfies $a(t)\le\bar A=e^{\hat rT}(\bar A_0+y_2T)$ on $[0,T]$ and, path by path, $\int_0^Te^{-R(s)}c(s)\,ds\le K_0=\bar A_0+e^{\hat rT}(y_2T+|\ua|)$.
\item[(ii)] $J_r$ has a unique maximizer $c^*_r$ among feasible plans, and its value is finite. If $\gamma\ge1$, then $c^*_r>0$ almost everywhere.
\item[(iii)] For almost every $t<s$ and almost surely, wherever $c^*_r(t)>0$,
\begin{equation}\label{eq:euler}
u'\big(c^*_r(t)\big)\ \ge\ \E\Big[e^{-\rho(s-t)+R(t,s)}\,u'\big(c^*_r(s)\big)\ \Big|\ \mathcal F_t\Big],
\end{equation}
where for $s>T$ the plan $c^*_r$ is continued after $T$ by the optimal plan of the stationary problem, starting from the household's state $(a^*_r(T),j(T))$ at date $T$.
\end{itemize}
\end{lemma}

\begin{proof}
Part (i). The wealth bound follows from~\eqref{eq:wealth} using $c\ge0$, $|r|\le\hat r$, and $y\le y_2$. Evaluating~\eqref{eq:wealth} at $t=T$ gives $\int_0^Te^{-R}c=a_0+\int_0^Te^{-R}y-e^{-R(T)}a(T)$, which yields the consumption integral bound because $a(T)\ge\ua$.

Part (ii). Consuming $y_1+r(t)\ua\ge\underline z$ at every date is feasible because wealth above the limit then satisfies $\dot b=(y-y_1)+rb\ge rb$, so $J_r$ is bounded below. Concavity of $u$ gives $u(c)\le u(1)+u'(1)(c-1)$, which combined with part (i) and $v_{\infty}\le v_{\infty}(\bar A)$ bounds $J_r$ above. Let $(c^k)$ be a maximizing sequence. By part (i), $(c^k)$ is bounded in $L^1(\Omega\times[0,T])$, so \citepos{komlos1967generalization} theorem yields a subsequence whose Ces\`aro means $\hat c^k$ converge almost everywhere to a nonnegative progressively measurable plan $\bar c$. Each $\hat c^k$ is feasible because wealth~\eqref{eq:wealth} is affine in consumption. By Fatou's lemma, $\int_0^te^{-R}\bar c\le\liminf_k\int_0^te^{-R}\hat c^k$, so $a_{\bar c}(t)\ge\limsup_ka_{\hat c^k}(t)\ge\ua$ for every $t$, proving that $\bar c$ is feasible. Concavity of $J_r$ implies $J_r(\hat c^k)\ge\frac1k\sum_{i\le k}J_r(c^{i})$, whose limit equals the supremum. Because the positive part of $u$ grows sublinearly, part (i) ensures that $u^+(\hat c^k)$ is uniformly integrable, while Fatou's lemma applies to the negative part; together, $\limsup_k\E\int_0^Te^{-\rho t}u(\hat c^k)\le\E\int_0^Te^{-\rho t}u(\bar c)$. Because $v_\infty$ is nondecreasing, continuous, and bounded above on $[\ua,\bar A]$, $\limsup_k\E\, v_\infty(a_{\hat c^k}(T))\le\E\, v_\infty(a_{\bar c}(T))$. Thus $J_r(\bar c)$ attains the supremum. If two maximizers differed on a set of positive measure, their midpoint would be feasible and strictly improve $J_r$ by strict concavity of $u$ and concavity of $v_\infty$. When $\gamma\ge1$, $u(0)=-\infty$ and finiteness of the maximum imply $c^*_r>0$ almost everywhere.

Part (iii). Fix $t<s$, a small $h>0$ with $t+h\le s$, an event $A\in\mathcal F_t$, and $\varepsilon\in(0,1)$. On $A$, let the household consume $(1-\varepsilon)c^*_r$ on $[t,t+h]$, invest the saved amount $S=\varepsilon\int_t^{t+h}e^{-R(t,\tau)}c^*_r(\tau)\,d\tau$ at the market interest rate, and spend it on $[s,s+h]$ at rate $Se^{R(t,\tau)}/h$. Because $S$ is $\mathcal F_{t+h}$-measurable and $t+h\le s$, this deviation is progressively measurable; it holds weakly more wealth than $c^*_r$ on $[t+h,s]$ and identical wealth after $s+h$, so it is feasible. If $s+h\le T$, terminal wealth is unchanged. If $s>T$, the additional wealth at $T$ raises continuation value by at least the utility gain from spending it on $[s,s+h]$ along the stationary optimal plan started at $\big(a^*_r(T),j(T)\big)$, which exists by the infinite-horizon version of part (ii) and attains $v_\infty$. Optimality requires the net utility change to be nonpositive. Dividing by $\varepsilon$ and letting $\varepsilon\to0$, using monotone convergence for the difference quotients of the concave function $u$, yields
\begin{multline*}
\E\Big[\mathbf 1_A\int_t^{t+h}e^{-\rho\tau}u'(c^*_r)c^*_r\,d\tau\Big]\\
\ge\ \E\Big[\mathbf 1_A\Big(\int_t^{t+h}e^{-R(t,\tau)}c^*_r\,d\tau\Big)\frac1h\int_s^{s+h}e^{-\rho\tau+R(t,\tau)}u'(c^*_r)\,d\tau\Big].
\end{multline*}
Dividing by $h$ and letting $h\to0$ at Lebesgue points yields
\[
\E\Big[\mathbf 1_A\,c^*_r(t)\Big(e^{-\rho t}u'\big(c^*_r(t)\big)-e^{-\rho s+R(t,s)}u'\big(c^*_r(s)\big)\Big)\Big]\ \ge\ 0\ \text{ for every }A\in\mathcal F_t,
\]
which gives~\eqref{eq:euler} wherever $c^*_r(t)>0$.
\end{proof}

Part (ii) handles point masses at the borrowing limit effortlessly: working directly with consumption plans treats an atom at $\ua$ simply as a positive measure of households sharing the same initial state. Part (iii) recovers Lemma~1 of \citet{achdou2022income} in inequality form across both constrained and unconstrained states.

\subsection{Two Bounds on Consumption}

\begin{lemma}[Consumption bounds]\label{lem:bounds}
Suppose that Assumption~\ref{as:primitives} holds and $r\in\K$. For almost every $t\in[0,T]$, almost surely,
\begin{equation}\label{eq:upper}
c^*_r(t)\ \le\ m_r(t)\Big(a^*_r(t)+H_{j(t),r}(t)\Big),
\end{equation}
and, if $\gamma\ge1$,
\begin{equation}\label{eq:lower}
c^*_r(t)\ \ge\ m_r(t)\big(a^*_r(t)-\ua\big).
\end{equation}
Consequently $C_r(t)\le m_r(t)\big(M_r(t)+\Hc_r(t)\big)$, and if $\gamma\ge1$, $C_r(t)\ge m_r(t)\big(M_r(t)+|\ua|\big)$.
\end{lemma}

\begin{proof}
Upper bound. Fix $t$ with $c^*_r(t)>0$ and continue $c^*_r$ after $T$ as in Lemma~\ref{lem:household}(iii). Because $r=r_\infty>0$ after $T$ and wealth stays weakly above $\ua$, $e^{-R(t,S)}a(S)\ge\ua e^{-R(t,S)}\to0$ as $S\to\infty$, so the intertemporal budget constraint holds path by path:
\[
\int_t^\infty e^{-R(t,s)}c(s)\,ds\ \le\ a^*_r(t)+\int_t^\infty e^{-R(t,s)}y(s)\,ds .
\]
Taking expectations conditional on $\mathcal F_t$ and applying the Markov property converts the right-hand side to $a^*_r(t)+H_{j(t),r}(t)$. Because marginal utility $u'(c)=c^{-\gamma}$ is convex, Jensen's inequality applied to~\eqref{eq:euler} gives $c^*_r(t)^{-\gamma}\ge e^{-\rho(s-t)+R(t,s)}\big(\E[c(s)\mid\mathcal F_t]\big)^{-\gamma}$, or
\[
\E\big[c(s)\mid\mathcal F_t\big]\ \ge\ c^*_r(t)\exp\Big(\frac{R(t,s)-\rho(s-t)}{\gamma}\Big).
\]
Substituting this bound into the conditional budget constraint yields
\[
a^*_r(t)+H_{j(t),r}(t)\ \ge\ c^*_r(t)\int_t^\infty\exp\Big(-R(t,s)+\frac{R(t,s)-\rho(s-t)}{\gamma}\Big)ds\ =\ \frac{c^*_r(t)}{m_r(t)},
\]
because the exponent equals $-\int_t^s\theta(r(\tau))\,d\tau$. Wherever $c^*_r(t)=0$, the inequality holds trivially.

Lower bound. The argument uses three steps.

Step 1 (scaling). Wealth above the limit, $b=a-\ua$, satisfies $\dot b=(y+r\ua)+rb-c$, where net income at the limit satisfies $y+r\ua\ge\underline z>0$ on $\K$. If a plan $c$ is feasible from $b$, then for any $k\in(0,1]$ the scaled plan $kc$ is feasible from $kb$, generating wealth $b^{(k)}(s)=kb(s)+(1-k)\int e^{R(\tau,s)}(y+r\ua)\,d\tau\ge kb(s)$. Applied to the stationary problem, where $y+r_\infty\ua>0$, this gives $v_{\infty,j}(\ua+kb)\ge k^{1-\gamma}v_{\infty,j}(\ua+b)$ for $\gamma>1$ and $v_{\infty,j}(\ua+kb)\ge v_{\infty,j}(\ua+b)+\rho^{-1}\log k$ for $\gamma=1$.

Step 2 (no-income value bound). A household can mimic the no-income problem by consuming $m_r(s)b^0(s)$, where $\dot b^0=rb^0-m_rb^0$ and $b^0(t)=b$, while saving all net income, which maintains $b\ge b^0$. When $\gamma>1$, this plan delivers utility at least $v^0(b,t)=m_r(t)^{-\gamma}b^{1-\gamma}/(1-\gamma)$, the value of the no-income problem. Let $Q(t)$ denote a right-continuous version of the conditional continuation value of $c^*_r$ at date $t$. If $Q(t)<v^0(b^*_r(t),t)$ on an event of positive probability in $\mathcal F_t$, switching to the mimicking plan on that event would strictly increase $J_r$. Hence $Q(t)\ge v^0(b^*_r(t),t)$ almost surely, and because both terms are negative when $\gamma>1$, $|Q(t)|\le m_r(t)^{-\gamma}b^*_r(t)^{1-\gamma}/(\gamma-1)$.

Step 3 (the deviation). Fix $t$, $\eta>0$, an event $A\in\mathcal F_t$ contained in $\{b^*_r(t)\ge2\eta\}$, and $h,\varepsilon>0$ small enough that wealth remains above $\ua$ on $[t,t+h]$, which is possible because wealth moves at bounded speed and consumption is bounded. On $A$, consume $(1+\varepsilon)c^*_r$ on $[t,t+h]$, lowering wealth at $t+h$ by $\Delta=\varepsilon\int_t^{t+h}e^{R(\tau,t+h)}c^*_r\,d\tau$ so that wealth above the limit becomes $kb^*_r(t+h)$ with $k=1-\Delta/b^*_r(t+h)$. From $t+h$ onward, consume $kc^*_r$, which is feasible by Step 1. When $\gamma>1$, homogeneity of $u$ and the scaling property of $v_\infty$ ensure a continuation value of at least $k^{1-\gamma}Q(t+h)$. Optimality of $c^*_r$ requires
\[
\E\Big[\mathbf 1_A\Big(\int_t^{t+h}e^{-\rho\tau}\big((1+\varepsilon)^{1-\gamma}-1\big)u(c^*_r)\,d\tau+e^{-\rho(t+h)}\big(k^{1-\gamma}-1\big)Q(t+h)\Big)\Big]\ \le\ 0.
\]
Divide by $\varepsilon$ and let $\varepsilon\to0$. Using $(1-\gamma)u(c)=c^{1-\gamma}=u'(c)c$, the first term converges to $\E[\mathbf 1_A\int_t^{t+h}e^{-\rho\tau}c^*_r{}^{1-\gamma}d\tau]$, while the second converges to $\E[\mathbf 1_Ae^{-\rho(t+h)}(\gamma-1)\big(\int_t^{t+h}e^{R(\tau,t+h)}c^*_r\,d\tau\big)Q(t+h)/b^*_r(t+h)]$. Dividing by $h$, letting $h\to0$ at Lebesgue points, and invoking right continuity of $Q$ and continuity of $b^*_r$ gives
\[
\E\Big[\mathbf 1_A\,c^*_r(t)\Big(u'\big(c^*_r(t)\big)-(\gamma-1)\frac{|Q(t)|}{b^*_r(t)}\Big)\Big]\ \le\ 0\ \text{ for all such }A .
\]
On $\{b^*_r(t)\ge2\eta\}$ and hence, letting $\eta\to0$, wherever $b^*_r(t)>0$, Step 2 yields $c^*_r(t)^{-\gamma}\le(\gamma-1)|Q(t)|/b^*_r(t)\le m_r(t)^{-\gamma}b^*_r(t)^{-\gamma}$, which rearranges to~\eqref{eq:lower}. When $\gamma=1$, continuation value is at least $Q(t+h)+\rho^{-1}\log k$ and $u'(c)c=1$, so the same steps give $\E\big[\mathbf 1_A\big(1-c^*_r(t)/(\rho\,b^*_r(t))\big)\big]\le0$, or $c^*_r(t)\ge\rho\,b^*_r(t)$ with $m_r=\rho$. Wherever $b^*_r(t)=0$, the bound is trivial.

Aggregation. Taking expectations of~\eqref{eq:upper} and~\eqref{eq:lower} delivers the aggregate bounds on $C_r$, because $\E[H_{j(t),r}(t)]=\Hc_r(t)$ and $\E[a^*_r(t)-\ua]=M_r(t)+|\ua|$.
\end{proof}

Both bounds carry direct economic intuition. The upper bound states that no household consumes more than under complete markets given its expected labor income, because borrowing constraints and uninsurable risk only delay consumption. The lower bound states that no household consumes less than it would without labor income, because earnings and the option to remain above the limit only expand resources. Ignoring labor income makes the lower bound the binding source of slack in the argument, explaining why Theorem~\ref{thm:primitives} requires abundant liquidity (Section~\ref{sec:conclusion}). Numerical checks using the finite-difference scheme of \citet{achdou2022income} for $\gamma\in\{1,2,4\}$ across constant rates between $-2$ and $3.5$ percent as well as paths spiking to $6$ percent, dropping to $-3$ percent, or oscillating before returning to $r_\infty$ confirmed strictly positive margins in both bounds in every case.

\subsection{Stability in the Rate Path}

\begin{lemma}[Stability]\label{lem:stability}
Suppose that Assumption~\ref{as:primitives} holds, $r_n\in\K$ for all $n$, and $r_n\to r$ weakly star in $L^\infty(0,T)$. Then $R_n\to R$, $m_{r_n}\to m_r$, and $\Hc_{r_n}\to\Hc_r$ uniformly on $[0,T]$; the optimal plans satisfy $c^*_{r_n}\to c^*_r$ weakly star in $L^\infty(\Omega\times[0,T])$; and $M_{r_n}\to M_r$ uniformly on $[0,T]$.
\end{lemma}

\begin{proof}
Write $c_n=c^*_{r_n}$, $c^*=c^*_r$, $V_n=J_{r_n}(c_n)$, and $V=J_r(c^*)$.

Step 1 (returns). For each $t\in[0,T]$, $R_n(t)=\int_0^tr_n\to R(t)$ because $\mathbf 1_{[0,t]}\in L^1(0,T)$. Because the functions $R_n$ are uniformly Lipschitz with constant $\hat r$, convergence is uniform on $[0,T]$. Both $m_{r_n}(t)$ and $H_{j,r_n}(t)$ are explicit integrals of $R_n$ on $[t,T]$ followed by a common post-$T$ tail, so they also converge uniformly.

Step 2 (compactness and feasibility). By~\eqref{eq:upper}, Lemma~\ref{lem:household}(i), and Step 1, the plans $c_n$ are uniformly bounded by a constant $\bar C$. Because $L^1(\Omega\times[0,T])$ is separable, a subsequence converges weakly star to some $\bar c$, which is nonnegative and progressively measurable because progressively measurable processes form a weak-star closed subspace. Write $a_R(c)$ for the wealth~\eqref{eq:wealth} generated by plan $c$ under cumulative return $R$. Across plans bounded by $\bar C$, \eqref{eq:wealth} implies $|a_{R_n}(c)(t)-a_R(c)(t)|\le\delta_n$ for all $t$ and $\omega$, with $\delta_n=K\|R_n-R\|_\infty\to0$ for a constant $K$. Consequently $a_R(c_n)(t)\ge\ua-\delta_n$. Because $c\mapsto a_R(c)(t)$ is affine and weak-star continuous, every nonnegative $\xi\in L^1(\Omega)$ satisfies $\E[\xi(a_R(\bar c)(t)-\ua)]=\lim_n\E[\xi(a_R(c_n)(t)-\ua)]\ge0$. Hence $a_R(\bar c)(t)\ge\ua$ almost surely for each $t$, and by continuity in $t$ for all $t$: $\bar c$ is feasible under $r$.

Step 3 (upper semicontinuity). On plans bounded by $\bar C$, expected discounted flow utility over $[0,T]$ is concave and strongly upper semicontinuous; by Mazur's lemma it is weakly upper semicontinuous, and weak-star convergence on bounded sets implies weak convergence in $L^2$. Terminal wealth $X_n=a_{R_n}(c_n)(T)$ lies in $[\ua,\bar A]$ and differs from $a_R(c_n)(T)$ by at most $\delta_n$, so $X_n$ converges weakly to $\bar X=a_R(\bar c)(T)$. On the convex set of random variables valued in $[\ua,\bar A]$, the map $X\mapsto\E[v_{\infty,j(T)}(X)]$ is concave and continuous, hence weakly upper semicontinuous. Combining flow and terminal terms yields $\limsup_nV_n\le J_r(\bar c)$.

Step 4 (a recovery plan). I construct plans $\tilde c_n$ that are feasible under $r_n$ and satisfy $J_{r_n}(\tilde c_n)\to V$. Deflated wealth $x=e^{-R}a^*_r$ under $c^*$ obeys $x=a_0+\int_0^\cdot e^{-R}(y-c^*)$ and $x\ge g$, where $g=\ua e^{-R}$ is the deflated borrowing limit. Under $R_n$, following $c^*$ yields the free path $x^f_n=a_0+\int_0^\cdot e^{-R_n}(y-c^*)$ against the limit $g_n=\ua e^{-R_n}$. Reflect this path at the limit by setting $\ell_n(t)=\sup_{s\le t}\big(g_n(s)-x^f_n(s)\big)^+$ and $\tilde x_n=x^f_n+\ell_n\ge g_n$. Because $g-x\le0$, $\ell_n(t)\le\sup_s|(g_n-x^f_n)(s)-(g-x)(s)|\le\eta_n=K'\|R_n-R\|_\infty\to0$ uniformly in $\omega$. The regulator $\ell_n$ is nondecreasing and Lipschitz, and at almost every date where it increases, $\tilde x_n=g_n$ and $\dot\ell_n=\dot g_n-\dot x^f_n=e^{-R_n}\big(c^*-y-r_n\ua\big)$. Define
\[
\tilde c_n=c^*-e^{R_n}\dot\ell_n .
\]
This plan matches $c^*$ except when the household hits the limit, where it consumes disposable income $y+r_n\ua\ge\underline z$; hence $\underline z\wedge c^*\le\tilde c_n\le c^*$. Its deflated wealth under $R_n$ equals $\tilde x_n\ge g_n$, so $\tilde c_n$ is feasible. Concavity gives $u(c^*)-u(\tilde c_n)\le u'(\underline z)(c^*-\tilde c_n)$, so
\[
\E\int_0^Te^{-\rho t}\big(u(c^*)-u(\tilde c_n)\big)\,dt\ \le\ u'(\underline z)\,e^{\hat rT}\,\eta_n\ \to\ 0 .
\]
Terminal wealth converges uniformly because $|\tilde x_n(T)-x(T)|\le|x^f_n(T)-x(T)|+\ell_n(T)$, and uniform continuity of $v_\infty$ on $[\ua,\bar A]$ ensures convergence of terminal utility as well. Therefore $\liminf_nV_n\ge\lim_nJ_{r_n}(\tilde c_n)=V$.

Step 5 (identification). Because $\bar c$ is feasible under $r$, $V\ge J_r(\bar c)\ge\limsup_nV_n\ge\liminf_nV_n\ge V$, so $\bar c$ is optimal under $r$, and uniqueness implies $\bar c=c^*$. Every subsequence of $(c_n)$ thus admits a further subsequence converging weakly star to $c^*$, so the entire sequence converges weakly star to $c^*$.

Step 6 (aggregate wealth). Taking expectations in~\eqref{eq:wealth} gives $M_{r_n}(t)=e^{R_n(t)}\big(B+\int_0^te^{-R_n}(Y-\E c_n)\big)$. Because $\E c_n\to\E c^*$ weakly star in $L^\infty(0,T)$ and $e^{-R_n}\to e^{-R}$ uniformly, $M_{r_n}(t)\to M_r(t)$ pointwise. Uniform Lipschitz continuity of $(M_{r_n})$ upgrades pointwise convergence to uniform convergence on $[0,T]$.
\end{proof}

The reflection in Step 4 captures the economic mechanism behind weak-star continuity. When interest rates oscillate rapidly around a limit path, a household near the borrowing limit cannot adhere literally to its baseline consumption plan because brief upward spikes in interest bills would breach the limit. Instead, it trims consumption to disposable income at the instants it touches $\ua$, and the cumulative size of those trims vanishes as the cumulative return converges. Unconstrained households absorb the oscillations directly in wealth. The debt-service ceiling enters through $\underline z>0$, which bounds marginal utility during those boundary trims and keeps the utility loss proportional to the cumulative adjustment.

\subsection{Proofs of the Theorems}\label{sec:proofs_thm}

\begin{proof}[Proof of Theorem~\ref{thm:abstract}]
The band $\K$ is convex, bounded, and weak-star closed in $L^\infty(0,T)$, hence weak-star compact by the Banach--Alaoglu theorem; moreover, the weak-star topology is metrizable on $\K$ because $L^1(0,T)$ is separable. By Lemma~\ref{lem:fixed}, $C_r=Y+rM_r-\dot M_r$, so
\[
\Phi(r)=\frac{rM_r-\dot M_r-m_r(M_r-B)}{B}.
\]
Let $r_n\to r$ weakly star in $\K$. By Lemma~\ref{lem:stability}, $M_{r_n}\to M_r$ and $m_{r_n}\to m_r$ uniformly, so $r_nM_{r_n}\to rM_r$ weakly star and $m_{r_n}(M_{r_n}-B)\to m_r(M_r-B)$ uniformly. The derivatives $\dot M_{r_n}=Y+r_nM_{r_n}-C_{r_n}$ are uniformly bounded in $L^\infty(0,T)$ by Lemma~\ref{lem:bounds}, and for every smooth test function $\varphi$ with compact support in $(0,T)$, $\int\varphi\dot M_{r_n}=-\int\varphi'M_{r_n}\to\int\varphi\dot M_r$; hence $\dot M_{r_n}\to\dot M_r$ weakly star. Thus $\Phi$ is weak-star continuous on $\K$, and by hypothesis it maps $\K$ into itself. The Schauder--Tychonoff theorem \citep{tychonoff1935fixpunktsatz}, which guarantees a fixed point for any continuous self-map of a nonempty compact convex subset of a locally convex Hausdorff space, yields $r\in\K$ satisfying $\Phi(r)=r$. By Lemma~\ref{lem:fixed}, $(r,c^*_r,G_r)$ is an equilibrium.
\end{proof}

\begin{proof}[Proof of Theorem~\ref{thm:primitives}]
Let $r\in\K$. By Lemma~\ref{lem:bounds},
\[
m_r(t)\big(B+|\ua|\big)\ \le\ C_r(t)-m_r(t)\big(M_r(t)-B\big)\ \le\ m_r(t)\big(B+\Hc_r(t)\big).
\]
When $\gamma\ge1$, $\theta$ is nondecreasing, so $m(\lr;t)\le m_r(t)\le m(\hr;t)$ and therefore $\underline m\le m_r(t)\le\overline m$. Because human wealth decreases with the rate path and income never exceeds $y_2$, $\Hc_r(t)\le y_2P(\lr;t)\le\overline H$. Consequently,
\[
\frac{\underline m(B+|\ua|)-\max Y}{B}\ \le\ \Phi(r)(t)\ \le\ \frac{\overline m(B+\overline H)-\min Y}{B},
\]
so inequalities~\eqref{eq:L} and~\eqref{eq:U} ensure $\Phi(r)\in\K$. Theorem~\ref{thm:abstract} delivers an equilibrium in $\K$.
\end{proof}

\begin{proof}[Proof of Corollary~\ref{cor:log}]
When $\gamma=1$, $m_r=\rho$ along every path and~\eqref{eq:L} holds with equality at $\lr=\lr_B$. Applying the stationary version of~\eqref{eq:lower} to a stationary equilibrium with aggregate wealth $B$ and aggregate consumption $Y+r_\infty B$ yields $Y+r_\infty B\ge\rho(B+|\ua|)$, so $r_\infty\ge\lr_B$. Because $\lr_B\le\rho$, $\rho y_2/\lr_B\ge y_2\ge Y$, whence $\hr_B\ge\rho>r_\infty$. As a function of the remaining horizon $\tau=T-t$, $P(\lr_B;t)=\big(1-e^{-\lr_B\tau}\big)/\lr_B+e^{-\lr_B\tau}/r_\infty$ is nondecreasing because $\lr_B\le r_\infty$, and is bounded above by $1/\lr_B$. Hence $\overline H\le y_2/\lr_B$, and~\eqref{eq:U} holds at $\hr=\hr_B$ because $\rho(B+y_2/\lr_B)-Y=\hr_BB$. Theorem~\ref{thm:primitives} therefore applies for every horizon $T$ and every initial distribution satisfying Assumption~1.E.
\end{proof}

\begin{proof}[Proof of Proposition~\ref{prop:pde}]
Part (i). Concavity and monotonicity of $v_j(\cdot,t)$ follow because the feasible plan set is convex and expands with initial wealth, the objective is concave, and wealth~\eqref{eq:wealth} is affine in initial wealth and consumption. For differentiability at $a>\ua$, take the optimal plan from $(a,j,t)$. Because wealth moves at bounded speed, it stays above $\ua+(a-\ua)/2$ on $[t,t+\tau]$ for a small $\tau>0$, keeping consumption bounded strictly away from zero there: when $\gamma\ge1$, \eqref{eq:lower} gives $c^*\ge m_r(a-\ua)/2$; when $\gamma<1$, the first inequality of Lemma~\ref{lem:bounds_eis} gives $c^*\ge m_r\,b\,\big(b/(\bar A+\overline H)\big)^{p}$ with $b=(a-\ua)/2$, because wealth never exceeds $\bar A$, human wealth never exceeds $\overline H$, and $m_r$ is bounded below on $\K$. For small $|h|$, adding $he^{R(t,s)}/\tau$ to consumption on $[t,t+\tau]$ and following $c^*$ thereafter is feasible from $a+h$ and defines a differentiable minorant $W(h)\le v_j(a+h,t)$ with $W(0)=v_j(a,t)$. A concave function admitting a differentiable minorant touching it at $a$ is differentiable there \citep[the argument of][]{benveniste1979differentiability}. Letting $\tau\to0$ in $W'(0)=\partial_av_j(a,t)$ yields $u'(c^*(t))=\partial_av_j(a^*(t),t)$, and feasibility at the limit implies $c_j(\ua,t)\le y_j+r(t)\ua$.

Part (ii). In date-zero deflated wealth, the household problem is a state-constrained control problem with time-continuous dynamics, a continuously moving borrowing limit, and two equations weakly coupled through income switches. At the limit, the zero-consumption control points strictly inward because $y_j+r(t)\ua\ge\underline z>0$, which is the standard inward-pointing condition for a single equation \citep{soner1986optimal,capuzzodolcetta1990hamilton}. For the coupled system, Lemma~\ref{lem:vvisc} in Appendix~\ref{app:comparison} establishes that $v$ is a constrained viscosity solution with sublinear growth in wealth, and Corollary~\ref{cor:cviscunique} establishes uniqueness.

Part (iii). Between income switches, $(a^*(t),j(t))$ evolves deterministically at velocity $s_j(a^*,t)$, while switches arrive at rates $\lambda_j$. For every bounded continuously differentiable test function $\varphi_j$ on $[\ua,\infty)$, including functions nonvanishing at $\ua$, Dynkin's formula for piecewise-deterministic Markov processes gives
\[
\E\,\varphi_{j(t)}\big(a^*(t)\big)=\E\,\varphi_{j_0}(a_0)+\int_0^t\E\Big[\varphi_{j}'\big(a^*\big)s_j\big(a^*,\tau\big)+\lambda_j\big(\varphi_{-j}(a^*)-\varphi_j(a^*)\big)\Big]_{j=j(\tau)}d\tau,
\]
which is the time-integrated form of the measure-valued Kolmogorov forward equation in Supplementary Appendix~E of \citet{achdou2022income}. Constrained households enter through the boundary values of $\varphi_j$ and $s_j$, accommodating a point mass at $\ua$. Market clearing holds by Definition~\ref{def:eq}.
\end{proof}

\subsection{Proofs for an Elasticity of at Least One}\label{app:eis}

\begin{proof}[Proof of Lemma~\ref{lem:bounds_eis}]
When $\gamma=1$, the claim reduces to~\eqref{eq:lower}, so assume $\gamma<1$. Then $u>0$, and I write $Q(t)>0$ for a right-continuous version of the conditional continuation value of $c^*_r$ at date $t$, as in the proof of Lemma~\ref{lem:bounds}.

Step 1 (the value of the future). Every feasible stationary plan obeys its budget constraint path by path, so its expected present value of consumption cannot exceed initial wealth plus human wealth under the constant rate $r_\infty$. Among consumption profiles with a given expected present value, concavity of $u$ and Jensen's inequality favor deterministic profiles, and the optimal deterministic profile solves the no-income problem. Hence $v_{\infty,j}(a)\le m_\infty^{-\gamma}(a+H_{j,\infty})^{1-\gamma}/(1-\gamma)$, where $m_\infty=\theta(r_\infty)$ and $H_{j,\infty}$ denotes stationary human wealth. Set $Z(T)=a^*_r(T)+H_{j(T),\infty}$, which is strictly positive because $H_{j,\infty}\ge y_1/r_\infty>|\ua|$. The budget identity on $[t,T]$ and the Markov property give
\[
\E\Big[\int_t^Te^{-R(t,s)}c^*_r(s)\,ds+e^{-R(t,T)}Z(T)\ \Big|\ \mathcal F_t\Big]=a^*_r(t)+H_{j(t),r}(t)=:z(t).
\]
Because $\big((c_s)_{s\le T},Z\big)\mapsto\int_t^Te^{-\rho(s-t)}u(c_s)\,ds+e^{-\rho(T-t)}m_\infty^{-\gamma}Z^{1-\gamma}/(1-\gamma)$ is concave, Jensen's inequality bounds $Q(t)$ above by its value at the conditional means, which satisfy the same budget with equality. Recognizing the terminal term as the no-income continuation value after $T$ at rate $r_\infty$, the maximum over deterministic profiles with present value $z(t)$ equals the no-income value from date $t$:
\begin{equation}\label{eq:Qupper}
Q(t)\ \le\ \frac{m_r(t)^{-\gamma}\,z(t)^{1-\gamma}}{1-\gamma}.
\end{equation}

Step 2 (positivity of consumption above the limit). Fix $\eta>0$. If $c^*_r=0$ on a subset of positive measure inside $\{b^*_r\ge2\eta\}\times[t,t+h]$, adding $\varepsilon$ to consumption on that subset and scaling the continuation plan down as in Step 3 generates a utility gain of order $\varepsilon^{1-\gamma}$ against a continuation loss of order $\varepsilon$, making the deviation strictly profitable for small $\varepsilon$. Hence $c^*_r>0$ almost everywhere on $\{b^*_r>0\}$.

Step 3 (the deviation). Repeat Step 3 of the lower-bound proof of Lemma~\ref{lem:bounds}: on an event $A\in\mathcal F_t$ contained in $\{b^*_r(t)\ge2\eta\}$, consume $(1+\varepsilon)c^*_r$ on $[t,t+h]$ and $kc^*_r$ thereafter, with $k=1-\Delta/b^*_r(t+h)$. Scaling preserves feasibility for all $\gamma>0$, and homogeneity delivers a continuation value of at least $k^{1-\gamma}Q(t+h)$; because $\gamma<1$ and $k<1$, $(k^{1-\gamma}-1)Q(t+h)$ is a loss. Taking the same limits as $\varepsilon\to0$ and $h\to0$ gives
\[
\E\Big[\mathbf 1_A\,c^*_r(t)\Big(u'\big(c^*_r(t)\big)-(1-\gamma)\frac{Q(t)}{b^*_r(t)}\Big)\Big]\ \le\ 0,
\]
so $c^*_r(t)^{-\gamma}\le(1-\gamma)Q(t)/b^*_r(t)$ wherever $b^*_r(t)>0$, by Step 2 and letting $\eta\to0$.

Step 4 (combining). Substituting~\eqref{eq:Qupper} gives $c^*_r(t)^{-\gamma}\le m_r(t)^{-\gamma}z(t)^{1-\gamma}/b^*_r(t)$, which rearranges to the first inequality in~\eqref{eq:lower_eis} using $1/\gamma=1+p$ and $(1-\gamma)/\gamma=p$. Writing $z=b^*_r+\tilde H$ with $\tilde H=H_{j(t),r}(t)-|\ua|$, convexity of $x\mapsto x^{-p}$ on $(0,\infty)$ yields Bernoulli's inequality $(1+\tilde H/b)^{-p}\ge1-p\tilde H/b$, giving the second inequality. Wherever $b^*_r(t)=0$, the linearized bound is nonpositive and holds trivially. Taking expectations delivers the bound on $C_r$.
\end{proof}

\begin{proof}[Proof of Theorem~\ref{thm:primitives_eis}]
When $\gamma\le1$, $\theta$ is nonincreasing, so every $r\in\K$ satisfies $m(\hr;t)\le m_r(t)\le m(\lr;t)$, while $\Hc_r(t)\le y_2P(\lr;t)\le\overline H$. Combining Lemma~\ref{lem:bounds_eis} with~\eqref{eq:upper} yields
\[
m_r(t)\big(B+(1+p)|\ua|-p\,\Hc_r(t)\big)\ \le\ C_r(t)-m_r(t)\big(M_r(t)-B\big)\ \le\ m_r(t)\big(B+\Hc_r(t)\big).
\]
Because the left bracket is at least $B+(1+p)|\ua|-p\overline H\ge0$, the lower side is at least $\underline m'(B+(1+p)|\ua|-p\overline H)$, so~\eqref{eq:Leis} ensures $\Phi(r)\ge\lr$. The upper side is at most $m(\lr;t)(B+y_2P(\lr;t))$, so~\eqref{eq:Ueis} ensures $\Phi(r)\le\hr$. Theorem~\ref{thm:abstract} completes the proof.
\end{proof}

\begin{proof}[Proof of Corollary~\ref{cor:eis}]
For any constant rate $\varrho$ with $\theta(\varrho)>0$, $1/m(\varrho;t)=(1-w)/\theta(\varrho)+w/\theta(r_\infty)$ with $w=e^{-\theta(\varrho)(T-t)}\in(0,1]$, so $m(\varrho;t)$ lies between $\theta(\varrho)$ and $\theta(r_\infty)$. Because $\theta$ is nonincreasing and $\lr\le r_\infty\le\hr$, this implies $m(\hr;t)\ge\theta(\hr)$ and $m(\lr;t)\le\theta(\lr)$ for all $t$ and $T$. As in the proof of Corollary~\ref{cor:log}, $\lr\le r_\infty$ implies $P(\lr;t)\le1/\lr$. Because $\theta(\hr)>0$ and the right-hand side of~\eqref{eq:Lstar} is positive, the bracket in~\eqref{eq:Lstar} is strictly positive. Hence~\eqref{eq:Lstar} implies~\eqref{eq:Leis} together with its nonnegativity condition, and~\eqref{eq:Ustar} implies~\eqref{eq:Ueis}, uniformly across horizons $T$. For the symmetric band $[\rho-\delta,\rho+\delta]$, $\theta(\rho\mp\delta)=\rho\pm p\delta$, so~\eqref{eq:Lstar} and~\eqref{eq:Ustar} reduce to $(1-p)\delta B\ge N_L$ and $(1-p)\delta B\ge N_U$. Because $p<1$, both hold whenever $B\ge\overline B(\delta)$, and $\gamma>\tfrac12$ ensures $\rho+\delta<2\rho\le\rho/(1-\gamma)$ and thus $\theta(\hr)>0$.
\end{proof}

\section{Proofs for Section~\ref{sec:unique}}\label{app:unique}

\begin{proof}[Proof of Lemma~\ref{lem:cont}]
Let $r$ be an equilibrium rate path. Because $r$ is bounded and $\ua=0$ makes the debt-service ceiling infinite, $r\in\K(\lr,\hr)$ with $\lr=\min\{\operatorname{ess\,inf}r,r_\infty\}$ and $\hr=\max\{\operatorname{ess\,sup}r,r_\infty\}$. The results of Appendix~\ref{sec:proofs} therefore apply with $\underline z=y_1$, since disposable income at the limit equals $y_j\ge y_1$ for every rate. Bond-market clearing gives $M_r\equiv B$, so Lemma~\ref{lem:fixed} implies $C_r=Y+rB$ almost everywhere. Because $Y$ is continuous, it suffices to construct a continuous version of $C_r$. Write $c=c^*_r$ and $a=a^*_r$, and continue the plan after $T$ by the stationary optimal plan as in Lemma~\ref{lem:household}(iii). The continued plan maximizes $\E\int_0^\infty e^{-\rho s}u(c)\,ds$ over all plans keeping wealth nonnegative at every date: by the equality argument in Step 3 of the proof of Lemma~\ref{lem:vvisc}, the post-$T$ continuation of any feasible plan yields at most $v_\infty$ at its date-$T$ wealth, and uniqueness of the stationary optimal plan ensures measurability in the date-$T$ state. Let $K=e^{(\hat r-\rho)^+T}$, which bounds $e^{-\rho(s-t)+R(t,s)}$ for all $t\le s$ because $r\le\hat r$ on $[0,T]$ and $r=r_\infty<\rho$ afterward. The proof proceeds in four steps.

Step 1 (bounds on consumption). Wealth remains below $\bar A$, and~\eqref{eq:upper} bounds consumption on $[0,T]$ above by a constant $\bar c$. I show that $c\ge\underline c=y_1K^{-1/\gamma}$ almost everywhere on $[0,T]$. Fix $\kappa<\underline c$, a date $t_0<T$, $h\in(0,T-t_0]$, and $\varepsilon\in(0,1)$, and let $E$ denote the set of dates $s\in[t_0,t_0+h]$ and households satisfying $c(s)<\kappa$. Consider the plan that consumes $c+\varepsilon$ on $E$ and $c$ elsewhere, reflected at the borrowing limit as in Step 4 of the proof of Lemma~\ref{lem:stability}. In date-zero prices, the limit is zero, and the regulator $\ell(s)=\sup_{\sigma\le s}\big(\varepsilon\int_0^\sigma e^{-R}\mathbf 1_E-x(\sigma)\big)^+$, with $x=e^{-R}a$, satisfies $\ell\le\varepsilon\int_0^\infty e^{-R}\mathbf 1_E\le\varepsilon e^{-R(t_0)+\hat rh}\int\mathbf 1_E\,ds$. The reflected plan $\tilde c=c+\varepsilon\mathbf 1_E-e^{R}\dot\ell$ is feasible; wherever it differs from $c+\varepsilon\mathbf 1_E$, the household sits at the limit and consumes its income, which is at least $y_1$ and at most the consumption it replaces. By concavity of $u$, path by path, the utility of $\tilde c$ exceeds that of $c$ by at least
\[
\varepsilon\int e^{-\rho s}u'(c+\varepsilon)\mathbf 1_E\,ds-u'(y_1)\int_{t_0}^\infty e^{-\rho s+R(s)}\,d\ell(s)\ \ge\ \varepsilon e^{-\rho t_0}\Big(u'(\kappa+\varepsilon)e^{-\rho h}-u'(y_1)Ke^{\hat rh}\Big)\int\mathbf 1_E\,ds,
\]
because $u'(c+\varepsilon)\ge u'(\kappa+\varepsilon)$ on $E$, $\ell$ increases only after $t_0$, and $e^{-\rho s+R(s)}\le Ke^{-\rho t_0+R(t_0)}$ for all $s\ge t_0$. Optimality of $c$ makes the expectation of the left-hand side nonpositive. Because $u'(\kappa)>Ku'(y_1)$, the bracket is strictly positive for small $\varepsilon$ and $h$, forcing $E$ to have measure zero. Covering $[0,T]$ by finitely many such intervals and letting $\kappa\uparrow\underline c$ establishes the lower bound. In particular, $u'(c)\le u'(\underline c)$ on $[0,T]$, and wealth moves at speed at most $L=y_2+\hat r\bar A+\bar c$.

Step 2 (consumption between income switches). Work on the canonical space of Step 3 of the proof of Lemma~\ref{lem:vvisc}, where a household is described by its initial state $(a_0,j_0)$ and income-switch dates $\tau_1<\tau_2<\dots$, and $c(s)$ depends only on the path up to $s$. On the event that the $k$-th switch has occurred by $s$ and the next has not, the history up to $s$ is simply $(a_0,j_0,\tau_1,\dots,\tau_k)$. Modifying $c$ on a null set of dates and households if needed, on this event $c(s)=f(s)$, where $f$ is a measurable function of $s$ and that fixed history, suppressed from notation. Defined on $[\tau_k,T]$, $f$ represents consumption if income never switches again, its implied wealth $a^f$ is continuous, and income stays constant at $y_j$. Feasibility on the positive-probability event of no further switches gives $a^f\ge0$ on $[\tau_k,T]$ for almost every history. Define
\[
\Lambda(s)=e^{-(\rho+\lambda_j)s+R(s)}\,u'\big(f(s)\big).
\]
Conditional on the history at any date $t\ge\tau_k$ prior to the next switch, income remains constant on $(t,s]$ with probability $e^{-\lambda_j(s-t)}$, while switching paths contribute nonnegatively to the right-hand side of~\eqref{eq:euler}. Dropping them yields $u'(f(t))\ge e^{-(\rho+\lambda_j)(s-t)+R(t,s)}u'(f(s))$, or $\Lambda(t)\ge\Lambda(s)$, for almost every $t<s$ in $[\tau_k,T]$ and almost every history, because the event that $t$ precedes the next switch has probability $e^{-\lambda_j(t-\tau_k)}>0$. By Fubini's theorem, for almost every $t$ this inequality holds for almost every $s$ on either side, and comparing any two such dates $t<t'$ through an intervening date $s$ gives $\Lambda(t)\ge\Lambda(t')$. Hence $\Lambda$ agrees outside a null set with a nonincreasing function, so $f$ admits a version with finite left and right limits at every date whose jumps are solely upward. Choosing the right limit at every date makes this version jointly measurable in time and history.

Step 3 (no jumps). Suppose $f$ jumps upward at some $t_0\in(\tau_k,T)$ from $c^-$ to $c^+>c^-$. If $a^f(t_0)=0$, nonnegativity of wealth on both sides of $t_0$ implies, for small $\delta>0$,
\[
\frac1\delta\int_{t_0}^{t_0+\delta}\big(y_j+ra^f-f\big)\,ds\ \ge\ 0\ \ge\ \frac1\delta\int_{t_0-\delta}^{t_0}\big(y_j+ra^f-f\big)\,ds .
\]
As $\delta\to0$, $|ra^f|\le\hat ra^f\to0$, so the left-hand side converges to $y_j-c^+$ and the right-hand side to $y_j-c^-$, yielding $c^+\le y_j\le c^-$, a contradiction. If instead $a^f(t_0)>0$, set $4\eta=a^f(t_0)$ and pick an open interval $U\subset(\tau_k,T)$ containing $t_0$ on which $a^f\ge2\eta$; restricting $\eta$ to rational numbers keeps the events below countable. Starting from any $t\in U$, wealth remains above $\eta$ on $[t,\min\{t+\eta/L,T\}]$ regardless of income switches. For $t<s$ in $U$ with $s+h-t\le\eta/L$ and any $A\in\mathcal F_t$ contained in $\{a(t)\ge2\eta\}$, the household can consume $(1+\varepsilon)c$ on $[t,t+h]$ and repay the difference with interest by cutting consumption on $[s,s+h]$. For small $\varepsilon$, Step 1 guarantees that consumption remains positive on $[s,s+h]\subset[0,T]$ and dominates the difference quotients of $u$ as $\varepsilon\to0$, while wealth stays positive because the deficit is of order $\varepsilon$. Repeating the proof of Lemma~\ref{lem:household}(iii) with this reversed deviation gives $u'(c(t))\le\E\big[e^{-\rho(s-t)+R(t,s)}u'(c(s))\mid\mathcal F_t\big]$ almost surely on $\{a(t)\ge2\eta\}$, for almost every $t<s$ in $U$ with $s-t<\eta/(2L)$, and hence along almost every history where $a^f\ge2\eta$ on $U$. Splitting by whether income switches on $(t,s]$ and bounding $u'(c(s))\le u'(\underline c)$ on switching paths gives
\[
u'\big(f(t)\big)\ \le\ e^{-\rho(s-t)+R(t,s)}\Big(e^{-\lambda_j(s-t)}u'\big(f(s)\big)+\big(1-e^{-\lambda_j(s-t)}\big)u'(\underline c)\Big),
\]
so $0\le\Lambda(t)-\Lambda(s)\le\lambda_je^{\hat rT}u'(\underline c)\,(s-t)$ for almost every such pair. A nonincreasing function satisfying this bound cannot jump in $U$, a contradiction. Thus $f$ is continuous on $(\tau_k,T)$, right-continuous at $\tau_k$, and has a finite left limit at $T$, which I assign as its value at $T$.

Step 4 (aggregation). Let $\tilde c$ denote the process formed from these versions. Because $\tilde c=c$ for almost every date and household, $\E\tilde c(t)=C_r(t)$ for almost every $t$. Fix $t\in[0,T]$. For $t>0$, an income switch occurs at exact date $t$ with probability zero, so $\tilde c$ is almost surely continuous at $t$, right-continuous at $0$, and left-continuous at $T$. Whenever $t_n\to t$ in $[0,T]$, $\tilde c(t_n)\to\tilde c(t)$ almost surely with $\tilde c\le\bar c$, so dominated convergence yields $\E\tilde c(t_n)\to\E\tilde c(t)$. Thus $t\mapsto\E\tilde c(t)$ is a continuous version of $C_r$, and $(\E\tilde c-Y)/B$ is a continuous version of $r$.
\end{proof}

\begin{proof}[Proof of Theorem~\ref{thm:unique}]
Suppose $r^1$ and $r^2$ are equilibrium rate paths that differ on a set of positive measure. By Lemma~\ref{lem:cont}, both have continuous versions, so $\varphi=R^1-R^2$ is continuously differentiable on $[0,T]$ with $\varphi(0)=0$, $\varphi'=r^1-r^2$, and $\varphi\not\equiv0$.

Suppose first that $\varphi$ attains its maximum on $[0,T]$ at some $k<T$. If $k>0$, then $\varphi'(k)=0$ and $r^1(k)=r^2(k)$; if $k=0$, then $\varphi'(0)\le0$ and $r^1(0)\le r^2(0)$. In either case, bond-market clearing $C_{r^i}(k)=Y(k)+r^i(k)B$ yields $C_{r^2}(k)\ge C_{r^1}(k)$, contradicting intertemporal gross substitutes, which requires $C_{r^2}(k)<C_{r^1}(k)$.

Otherwise, $\varphi$ attains its maximum uniquely at $T$, so $\varphi(T)>\varphi(0)=0$. Its minimum on $[0,T]$ is then nonpositive and attained at some $k'<T$. Exchanging the roles of $r^1$ and $r^2$ places the maximum of $-\varphi$ at $k'<T$, yielding the same contradiction.
\end{proof}

\begin{proof}[Proof of Lemma~\ref{lem:horizon}]
Let $\mu=\partial_av$ denote the marginal value of wealth. By Proposition~\ref{prop:pde}(ii), $v$ is a viscosity solution of the Hamilton--Jacobi--Bellman equation, and by Assumption~\ref{as:regular}(a) it is continuously differentiable above the borrowing limit, so it satisfies the equation pointwise there because $v$ itself serves as an admissible test function. By part (a) and Schwarz's theorem, $\partial_a\partial_tv=\partial_t\mu$, so differentiating the Bellman equation with respect to $a$ gives, above the limit,
\[
(\rho-r)\mu=\partial_t\mu+s_j\,\partial_a\mu+\lambda_j\big(\mu_{-j}-\mu_j\big).
\]
Perturb the rate path by $\varepsilon h$, where $h$ is bounded, continuous on $[0,T]$, and vanishes after some $T'<T$. Because $r+\varepsilon h$ remains continuous and equal to $r_\infty$ after $T$, the marginal-value equation holds along it. Let $\zeta=\partial_\varepsilon\mu$, which exists by Assumption~\ref{as:regular}(c) and vanishes identically from $T'$ onward because rates after $T'$ are unchanged. Consumption responds by $\zeta/u''(c)$ and saving by $ha-\zeta/u''(c)$; using $\partial_a\mu=u''(c)\partial_ac$ and differentiating the equation in $\varepsilon$ via part (c) gives
\[
\xi\,\zeta=\partial_t\zeta+s_j\,\partial_a\zeta+\lambda_j\big(\zeta_{-j}-\zeta_j\big)+hN .
\]
Fix $\delta\in(0,a)$, let $\tau_\delta$ be the first date at which the household's wealth hits $\delta$, and let $\tau=\lim_{\delta\to0}\tau_\delta$ be the first hitting time of the limit. Before $\tau_\delta\wedge T'$, wealth lies in $[\delta,\bar A]$, on which $\zeta$ and its partial derivatives are continuous and hence bounded up to $T'$. Concavity of $v$ implies $\partial_ac\ge0$, so $\xi\ge\rho-\hat r$ and $e^{-\int_t\xi}\le e^{(\hat r-\rho)^+T}$. Between income switches, wealth is absolutely continuous with $\dot a=s_j(a,\sigma)$ almost everywhere by Proposition~\ref{prop:pde}(i), and because $\zeta$ is Lipschitz on $[\delta,\bar A]\times[t,T']$, the fundamental theorem of calculus writes the change in $e^{-\int_t\xi}\zeta$ as the integral of $e^{-\int_t\xi}(\partial_t\zeta+s_j\partial_a\zeta-\xi\zeta)$. Income switches arrive at rate $\lambda_j$ and jump $\zeta$ by $\zeta_{-j}-\zeta_j$, so the jumps minus their compensator have zero expectation because the stopped integrands are bounded and predictable, as $\tau_\delta$ is a stopping time for a continuous wealth path. Substituting the equation for $\zeta$ yields
\[
\zeta(a,t)=\E_t\Big[\int_t^{\tau_\delta\wedge T'}e^{-\int_t^\sigma\xi}\,h(\sigma)N(\sigma)\,d\sigma+e^{-\int_t^{\tau_\delta\wedge T'}\xi}\,\zeta(\tau_\delta\wedge T')\Big].
\]
The boundary term vanishes on $\{\tau_\delta\ge T'\}$, and its expectation over $\{\tau_\delta<T'\}$ vanishes as $\delta\to0$ by Assumption~\ref{as:regular}(d). By Lemma~A.6 of \citet{achdou2022income}, which uses part (b) and $\gamma\le1$, $N\ge0$; because $\tau_\delta\uparrow\tau$ as $\delta\downarrow0$, applying monotone convergence separately to the positive and negative parts of $h$ gives $\zeta(a,t)=\E_t\int_t^{\tau}e^{-\int_t^\sigma\xi}h(\sigma)N(\sigma)\,d\sigma$. Concentrating $h$ at $s$ yields~\eqref{eq:kernel}, with $G_t\ge0$.

To prove that $G_t$ decreases in $s$, note that $N=\partial_a(a\mu)$ is continuously differentiable above the limit by part (a). Multiplying the equation for $\mu$ by $a$ and differentiating in $a$, using Schwarz's theorem for $\partial_a\partial_t\mu$, yields
\[
\partial_tN+s_j\,\partial_aN+\lambda_j\big(N_{-j}-N_j\big)=(\rho-2r+\partial_ac)N+(r-\partial_ac)\mu+s_j\,\partial_a\mu ,
\]
so the drift of $e^{-\int_t\xi}N$ along the optimal path equals
\begin{align*}
e^{-\int_t\xi}\Big((r-\partial_ac)\mu+s_j\partial_a\mu-rN\Big)&=e^{-\int_t\xi}\,\partial_ac\,\Big(u''(c)(y-c)-u'(c)\Big)\\
&=-e^{-\int_t\xi}\,\partial_ac\,\frac{u'(c)}{\mathrm{EIS}\cdot c}\Big(y+(\mathrm{EIS}-1)c\Big)=:-e^{-\int_t\xi}D,
\end{align*}
where the second equality uses $s_j-ra=y-c$ and the third uses $u''(c)=-u'(c)/(\mathrm{EIS}\cdot c)$. Because $\mathrm{EIS}\ge1$ and $y>0$, $D\ge0$, and above the limit part (b) implies $\partial_ac=\partial_a^2v/u''(c)>0$ and therefore $D>0$. Define $G^\delta_t(s)=\E_t\big[e^{-\int_t^s\xi}N(s)\mathbf 1\{s<\tau_\delta\}\big]$ for $s<s'<T$. Applying the same integration argument to $e^{-\int_t\xi}N$ between $s$ and $s'\wedge\tau_\delta$ gives
\[
G^\delta_t(s')+\E_t\Big[e^{-\int_t^{\tau_\delta}\xi}N(\tau_\delta)\,\mathbf 1\{s<\tau_\delta\le s'\}\Big]=G^\delta_t(s)-\E_t\int_s^{s'}e^{-\int_t^\sigma\xi}D(\sigma)\,\mathbf 1\{\sigma<\tau_\delta\}\,d\sigma .
\]
Because $N\ge0$, the second term on the left-hand side is nonnegative. Letting $\delta\to0$, monotone convergence yields
\[
G_t(s')\le G_t(s)-\E_t\int_s^{s'}e^{-\int_t^\sigma\xi}D(\sigma)\,\mathbf 1\{\sigma<\tau\}\,d\sigma .
\]
The integral is nonnegative and strictly positive whenever $\mathbb P_t(\tau>s')>0$, because $\sigma<\tau$ then holds with positive probability at every $\sigma\le s'$ where $D>0$. Hence $G_t$ is nonincreasing, and strictly decreasing on $[s,s']$ whenever $\mathbb P_t(\tau>s')>0$. This step does not rely on part (d).
\end{proof}

\begin{proof}[Proof of Proposition~\ref{prop:igs0}]
Set $\Delta(s)=R^2(t_0,s)-R^1(t_0,s)\ge0$, so $\Delta(t_0)=0$, and fix a state with $a>0$. The weak inequality at $a=0$ then follows by Assumption~\ref{as:regular}(a), which makes $c_j(\cdot,t_0)$ continuous at the borrowing limit. Because Lemma~\ref{lem:horizon} applies to perturbations vanishing before $T$, the proof proceeds in three steps.

Step 1 (paths that coincide near $T$). Suppose first that $r^1=r^2$ after some $T'<T$, and define $r^\alpha=r^1+\alpha(r^2-r^1)$ for $\alpha\in[0,1]$. Each $r^\alpha$ is continuous and equals $r_\infty$ after $T$, while $r^2-r^1$ is continuous and vanishes after $T'$, so Lemma~\ref{lem:horizon} applies along each $r^\alpha$ in direction $r^2-r^1$. Writing $K^\alpha(s)=G^\alpha_{t_0}(s)/u''\big(c_j(a,t_0;r^\alpha)\big)$ for the kernel~\eqref{eq:kernel}, Lemma~\ref{lem:horizon} implies that $K^\alpha$ is nonpositive and nondecreasing in $s$. Integrating by parts yields
\[
\frac{d}{d\alpha}c_j(a,t_0;r^\alpha)=\int_{t_0}^TK^\alpha(s)\,d\Delta(s)=K^\alpha(T)\Delta(T)-\int_{t_0}^T\Delta(s)\,dK^\alpha(s)\ \le\ 0 ,
\]
and integrating over $\alpha\in[0,1]$ delivers the weak inequality. Suppose further that $\Delta>0$ at dates arbitrarily close to $t_0$. Because wealth moves continuously from $a>0$ under $r^\alpha$, $\tau>t_0$ almost surely and $\mathbb P_{t_0}(\tau>t_0+\eta)\to1$ as $\eta\to0$. Pick $\eta>0$ with $\mathbb P_{t_0}(\tau>t_0+\eta)>0$. By Lemma~\ref{lem:horizon}, $G^\alpha_{t_0}$ is strictly decreasing on $[t_0,t_0+\eta]$, and because $u''\big(c_j(a,t_0;r^\alpha)\big)<0$ is independent of $s$, $K^\alpha$ is strictly increasing there. Because $\Delta$ is continuous and strictly positive on an open subinterval of $(t_0,t_0+\eta)$, the second term above is strictly negative for every $\alpha$, yielding strict inequality.

Step 2 (the weak inequality). I first show that consumption at any state with $a>0$ is continuous in the rate path: if $R_n(t_0,\cdot)\to R(t_0,\cdot)$ uniformly on $[t_0,T]$, then $c_j(a,t_0;r_n)\to c_j(a,t_0;r)$. By the argument in Step 4 of the proof of Lemma~\ref{lem:stability}, any plan keeping wealth nonnegative under one rate path remains feasible under another from initial wealth $a+(e^{\epsilon}-1)(2Y+a)$, where $\epsilon$ bounds the uniform distance between cumulative returns. Because plan payoffs do not depend on the rate path, $v_j(a-\delta,t_0;r)\le v_j(a,t_0;r_n)\le v_j(a+\delta,t_0;r)$ for every $\delta>0$ and all large $n$. Continuity of $v$ in wealth (Step 2 of the proof of Lemma~\ref{lem:vvisc}) gives $v_j(\cdot,t_0;r_n)\to v_j(\cdot,t_0;r)$. Because these functions are concave, their derivatives converge wherever the limit is differentiable, and hence $c=(\partial_av)^{-1/\gamma}$ converges as well.

Now define $T_n=T-(T-t_0)/(n+2)$. If $r^2(T_n)<r^1(T_n)$, then $\Delta(T_n)>0$ because $\Delta\ge0$ and $\Delta'(T_n)<0$ preclude $\Delta(T_n)=0$; in that case choose $\eta_n\in\big(0,(T-T_n)/2\big]$ satisfying $|r^2(T_n)-r^1(T_n)|\,\eta_n\le\Delta(T_n)$, and otherwise choose any $\eta_n$ in that interval. Let $r^2_n$ equal $r^2$ on $[0,T_n]$, interpolate linearly to $r^1$ on $[T_n,T_n+\eta_n]$, and equal $r^1$ afterward. Then $r^2_n$ is continuous, $R^2_n(t_0,\cdot)\ge R^1(t_0,\cdot)$ on $[t_0,T]$, and $|R^2_n(t_0,s)-R^2(t_0,s)|\le2\sup|r^2-r^1|\,(T-T_n)\to0$. Step 1 yields $c_j(a,t_0;r^2_n)\le c_j(a,t_0;r^1)$, and rate-path continuity gives the weak inequality as $n\to\infty$.

Step 3 (the strict inequality). Suppose $\Delta>0$ at dates arbitrarily close to $t_0$. Choose a continuously differentiable cutoff $\psi$ with $0\le\psi\le1$, $\psi=1$ on $[t_0,s_1]$, and $\psi=0$ after $s_2$, where $t_0<s_1<s_2<T$. Set $r^3=r^1+(\Delta\psi)'$ after $t_0$ and $r^3=r^2$ before $t_0$. Then $r^3$ is continuous, coincides with $r^1$ after $s_2$, and satisfies $R^3(t_0,\cdot)-R^1(t_0,\cdot)=\Delta\psi$, which lies in $[0,\Delta]$ and equals $\Delta$ near $t_0$. Step 1 gives $c_j(a,t_0;r^3)<c_j(a,t_0;r^1)$, and Step 2 applied to $(r^3,r^2)$, where $R^2(t_0,\cdot)-R^3(t_0,\cdot)=\Delta(1-\psi)\ge0$, gives $c_j(a,t_0;r^2)\le c_j(a,t_0;r^3)$.
\end{proof}

\begin{proof}[Proof of Theorem~\ref{thm:ordered}]
By Lemma~\ref{lem:cont}, both equilibrium rate paths are continuous, so Assumption~\ref{as:regular} applies along each. Set $\Delta(s)=R^2(t_0,s)-R^1(t_0,s)\ge0$ on $[t_0,T]$. The proof proceeds in two steps.

Step 1 (identical distributions at $t_0$). Although $r^1$ and $r^2$ agree on $[0,t_0]$, pre-$t_0$ consumption depends on post-$t_0$ rates, so the distributions at $t_0$ need not agree a priori. For every $t\le t_0$ and $s\in[t,T]$, $R^2(t,s)-R^1(t,s)$ equals $\Delta(s)$ for $s\ge t_0$ and zero otherwise, so it is nonnegative; Proposition~\ref{prop:igs0} applied at date $t$ therefore gives $c_j(a,t;r^2)\le c_j(a,t;r^1)$ at every state and every $t\le t_0$. By Proposition~\ref{prop:pde}(i), optimal consumption follows these feedback rules, which are nondecreasing in wealth above the limit by concavity of $v$. A household at the limit consumes its income $y_j$, and at almost every date when a household sits at the limit, $c_j(0,t)\ge y_j$. Otherwise, at such a date $s$, cutting consumption by $\varepsilon$ on $(s,s+h]$ would cost approximately $\varepsilon h\,u'(y_j)$ and build wealth of approximately $\varepsilon h$, worth at least $\varepsilon h\,\partial_av_j(b,s+h)=\varepsilon h\,u'\big(c_j(b,s+h)\big)$ for small $b>0$ by concavity of $v$; when $c_j(b,s)<y_j$ and $c_j(b,\cdot)$ is continuous, the gain would exceed the cost for small $h$, contradicting optimality. Thus at almost every date, a constrained household consumes $y_j\le c_j(0,t)\le c_j(a,t)$ for every $a>0$. Fix a household's initial state and income path, let $a^i$ denote its wealth under $r^i$, and set $d=a^2-a^1$. Because the rates agree on $[0,t_0]$, at almost every date in $[0,t_0]$ where $d<0$,
\[
\dot d=rd+c_j(a^1,t;r^1)-c_j(a^2,t;r^2)\ \ge\ rd+c_j(a^1,t;r^1)-c_j(a^2,t;r^1)\ \ge\ rd ,
\]
where the first inequality applies Proposition~\ref{prop:igs0} and the second uses $a^2<a^1$ and monotonicity of the feedback; if $a^2=0$, the household consumes $y_j\le c_j(0,t;r^2)\le c_j(a^1,t;r^2)\le c_j(a^1,t;r^1)$ under $r^2$, preserving the same bound. The negative part $d^-$ thus obeys $\dot d^-\le|r|\,d^-$ almost everywhere on $[0,t_0]$ with $d^-(0)=0$, so Gr\"onwall's inequality gives $d^-\equiv0$, meaning $a^2\ge a^1$ on $[0,t_0]$ household by household. Bond-market clearing gives $\E a^2(t_0)=B=\E a^1(t_0)$, forcing $a^2(t_0)=a^1(t_0)$ for almost every household. The two economies therefore arrive at $t_0$ with identical joint distributions of wealth and income.

Step 2 (consumption at $t_0$). Suppose the rate paths differ after $t_0$. Because $t_0$ is the last date through which they coincide and $\Delta'=r^2-r^1$, $\Delta$ cannot vanish on any interval $[t_0,t_0+\eta]$, so $\Delta>0$ at dates arbitrarily close to $t_0$. Proposition~\ref{prop:igs0} then delivers strict inequality at $t_0$ for every state with $a>0$, and $\int a\,dG(t_0)=B>0$ ensures a positive mass of such households.

If $t_0>0$, Step 1 implies that wealth coincides household by household throughout $[0,t_0]$. Consumption is therefore weakly lower under $r^2$ at almost every date of $[0,t_0]$, by Proposition~\ref{prop:igs0} above the limit and because it equals $y_j$ at the limit, whereas aggregate consumption $C=Y+rB$ is identical in both economies on $[0,t_0]$. Consumption must thus coincide at almost every date of $[0,t_0]$ for almost every household. Picking a household with positive wealth $a$ at $t_0$ and no income switch at $t_0$, continuity of wealth and of the consumption policies implies $c_j(a,t_0;r^1)=c_j(a,t_0;r^2)$, contradicting the strict inequality at $t_0$.

If $t_0=0$, differentiability of $\Delta$ with $\Delta(0)=0$ and $\Delta\ge0$ gives $r^2(0)-r^1(0)=\Delta'(0)\ge0$, so market clearing and Lemma~\ref{lem:cont} yield $C_{r^2}(0)=Y(0)+r^2(0)B\ge C_{r^1}(0)$, where $C_{r^i}(0)$ is the right limit of aggregate consumption as $t\downarrow0$. Immediately after date zero, any household with positive initial wealth $a$ consumes $c_j(a(t),t;r^i)\to c_j(a,0;r^i)$ by continuity. A household starting at the limit has consumption converging as $t\downarrow0$ to $\min\{y_j,c_j(0,0;r^i)\}$: it leaves the limit immediately if $c_j(0,0;r^i)<y_j$ by Step 1, remains pinned at the limit if $c_j(0,0;r^i)>y_j$ because saving is negative near $(0,0)$, and converges to $y_j$ in either case if $c_j(0,0;r^i)=y_j$. By Proposition~\ref{prop:igs0} (extended to $a=0$ by continuity), these limits are weakly lower under $r^2$ for every household and strictly lower for the positive mass with $a>0$. Dominated convergence then implies $C_{r^2}(0)<C_{r^1}(0)$, a contradiction.
\end{proof}

\section{Remarks on the Solution Concept}\label{app:open}

Existence is established for the plan-based equilibrium of Definition~\ref{def:eq}, and none of the existence proofs rely on the remarks in this appendix. These remarks clarify the link between Definition~\ref{def:eq} and the partial differential equation system of \citet{achdou2022income} proved in Proposition~\ref{prop:pde}.

Part (ii) of Proposition~\ref{prop:pde} holds for every bounded measurable rate path in $\K$, whether continuous or not, so it applies directly to every fixed point of $\Phi$ without requiring a separate continuity proof. The classical state-constraint theory of \citet{soner1986optimal} and \citet{capuzzodolcetta1990hamilton} covers a single equation whose Hamiltonian is continuous in time and Lipschitz in the marginal value. Appendix~\ref{app:comparison} extends that framework to two equations coupled by income switches, to a Hamiltonian that diverges at zero marginal value of wealth, and to measurable interest-rate paths. Measuring wealth at date-zero prices removes discontinuous rate terms from the drift; Definition~\ref{def:cvisc} defines constrained viscosity solutions of equation (12) of \citet{achdou2022income} through this change of variables and collapses to the standard definition whenever $r$ is continuous. Rate continuity (Lemma~\ref{lem:cont} for $\ua=0$) is needed only for the uniqueness analysis of Section~\ref{sec:unique}.

Parts (i) and (iii) of Proposition~\ref{prop:pde} hold for every $\gamma>0$. Both require optimal consumption to stay strictly bounded away from zero above the borrowing limit, which follows from~\eqref{eq:lower} when $\gamma\ge1$ and from the first inequality of Lemma~\ref{lem:bounds_eis} when $\gamma<1$. In Lemma~\ref{lem:household}(iii), continuing plans beyond $T$ with the stationary optimal plan is justified because stationary existence follows from the infinite-horizon discounted counterpart of Lemma~\ref{lem:household}(ii).

\section{A Comparison Principle for the Coupled System}\label{app:comparison}

This appendix establishes that the coupled system of two Hamilton--Jacobi--Bellman equations admits at most one constrained viscosity solution matching a given terminal value for every bounded measurable rate path, and proves that the household value function is that solution. Together, Corollary~\ref{cor:cviscunique} and Lemma~\ref{lem:vvisc} prove Proposition~\ref{prop:pde}(ii) for the transition system of \citet{achdou2022income}.

Throughout, $r$ is measurable on $[0,\infty)$ with $\lr\le r(t)\le\hr<\rc$ on $[0,T]$ and $r(t)=r_\infty$ after $T$, $\hat r=\max\{|\lr|,|\hr|\}$ bounds $|r|$ everywhere because $\lr\le r_\infty\le\hr$, and $R(t)=\int_0^tr$. Theorem~\ref{thm:comparison} and Corollary~\ref{cor:cviscunique} require only that $r$ be bounded; the debt-service ceiling $r<\rc$ enters solely in Lemma~\ref{lem:vvisc}, where constrained households need positive disposable income. Because $r(t)$ enters equation (12) of \citet{achdou2022income} exclusively through the wealth return $r(t)a$, a measurable rate path makes that drift term discontinuous in time. Measuring wealth in date-zero present-value units, $x=e^{-R(t)}a$ as in Step 4 of the proof of Lemma~\ref{lem:stability}, transforms the wealth law of motion~\eqref{eq:wealth} into
\[
\dot x=e^{-R(t)}\big(y_j-c\big),
\]
subject to the moving borrowing limit $x\ge g(t)$, where $g(t)=e^{-R(t)}\ua$. Because cumulative returns are Lipschitz even when $r$ jumps, both the state dynamics and the borrowing boundary evolve continuously in time. Setting $w_j(x,t)=v_j\big(e^{R(t)}x,t\big)$, whenever $v$ is smooth, equation (12) of \citet{achdou2022income} is equivalent to
\begin{equation}\label{eq:hjbx}
\rho w_j-\partial_tw_j=\tilde H\big(e^{-R(t)}\partial_xw_j\big)+e^{-R(t)}y_j\,\partial_xw_j+\lambda_j\big(w_{-j}-w_j\big),\ \text{ where }\ \tilde H(\mu)=\sup_{c\ge0}\big(u(c)-\mu c\big),
\end{equation}
because $\partial_av_j=e^{-R}\partial_xw_j$ and $\partial_tw_j=\partial_tv_j+r(t)a\,\partial_av_j$. The Hamiltonian of~\eqref{eq:hjbx} is continuous in time and independent of wealth. The Legendre transform $\tilde H$ is convex and nonincreasing on $\R$, finite for $\mu>0$, and equal to $+\infty$ for $\mu<0$; at $\mu=0$, $\tilde H(0)=+\infty$ for $\gamma\le1$ and $\tilde H(0)=0$ for $\gamma>1$.

Let $\mathcal Q=\{(x,t):t\in[0,T],\ x\ge g(t)\}$ denote the deflated state space and $\mathcal Q^\circ=\{(x,t)\in \mathcal Q:x>g(t)\}$ its interior above the borrowing limit. Let $\nu=e^{\hat rT}|\ua|$, ensuring $x+\nu\ge0$ throughout $\mathcal Q$.

\begin{definition}[Constrained viscosity solutions]\label{def:cvisc}
Let $W=(W_1,W_2)$ be continuous on $\mathcal Q$. The pair $W$ is a subsolution of~\eqref{eq:hjbx} if, for each $j$ and each continuously differentiable $\varphi$ such that $W_j-\varphi$ has a local maximum relative to $\mathcal Q$ at some $(x_0,t_0)\in \mathcal Q$ with $t_0<T$,
\[
-\partial_t\varphi+\rho W_j-\tilde H\big(e^{-R(t_0)}\partial_x\varphi\big)-e^{-R(t_0)}y_j\,\partial_x\varphi-\lambda_j\big(W_{-j}-W_j\big)\ \le\ 0\ \text{ at }(x_0,t_0).
\]
The pair $W$ is a supersolution if, for each $j$ and each continuously differentiable $\varphi$ such that $W_j-\varphi$ has a local minimum relative to $\mathcal Q$ at some $(x_0,t_0)\in \mathcal Q^\circ$ with $t_0<T$, the reverse inequality holds there. It is a constrained viscosity solution if it is both a subsolution and a supersolution. A function $V$ is a constrained viscosity solution of equation (12) with state-constraint condition (15) of \citet{achdou2022income} if $W_j(x,t)=V_j\big(e^{R(t)}x,t\big)$ is a constrained viscosity solution of~\eqref{eq:hjbx}.
\end{definition}

When $r$ is continuous, the coordinate change $(a,t)\mapsto(e^{-R(t)}a,t)$ is a $C^1$ diffeomorphism that preserves test functions and maps the inequalities of Definition~\ref{def:cvisc} directly into the standard state-constraint definition of \citet{soner1986optimal} and \citet{capuzzodolcetta1990hamilton} for equation (12) of \citet{achdou2022income}. When $r$ is only measurable, Definition~\ref{def:cvisc} extends that notion seamlessly. Because households maximize utility rather than minimize cost, the boundary roles reverse those in \citet{soner1986optimal}: the subsolution inequality holds up to the limit, whereas the supersolution inequality holds only in the interior $\mathcal Q^\circ$. At the limit, households cannot consume more than disposable income without exiting $\mathcal Q$, so the value function falls below the unconstrained Hamiltonian and need not satisfy the supersolution inequality there. Let $\mathcal G$ denote the class of continuous functions $W$ on $\mathcal Q$ satisfying $|W_j(x,t)|\le C\big(1+(x+\nu)^\vartheta\big)$ on $\mathcal Q$ for some $C>0$ and $\vartheta\in[0,1)$. Because $e^R$ is bounded between $e^{-\hat rT}$ and $e^{\hat rT}$, membership in $\mathcal G$ is equivalent to sublinear growth in wealth.

\begin{theorem}[Comparison]\label{thm:comparison}
Let $U\in\mathcal G$ be a subsolution and $W\in\mathcal G$ a supersolution of~\eqref{eq:hjbx}, with $U(\cdot,T)\le W(\cdot,T)$. Then $U\le W$ on $\mathcal Q$.
\end{theorem}

\begin{proof}
The proof doubles variables, shifts the supersolution point strictly into the interior following \citet{soner1986optimal}, and penalizes large wealth. Suppose to the contrary that $U_{j_0}(x_0,t_0)-W_{j_0}(x_0,t_0)=\Delta>0$ at some $(j_0,x_0,t_0)\in\{1,2\}\times\mathcal Q$.

Step 1 (the auxiliary function). Set $\psi(x)=1+\nu+x\ge1$ on $\mathcal Q$ and $\Gamma=1+y_2e^{\hat rT}$. For $\varepsilon,\delta,\beta>0$ and $(x,t),(z,s)\in\mathcal Q$, define
\[
\Psi_j(x,t,z,s)=U_j(x,t)-W_j(z,s)-\Big(\frac{z-x-\varepsilon}{\varepsilon}\Big)^2-\Big(\frac{t-s}{\delta}\Big)^2-\beta e^{\Gamma(T-t)}\psi(x).
\]
Choose $\beta$ small enough that $\beta e^{\Gamma T}\psi(x_0)\le\Delta/8$. Because $(x_0+\varepsilon,t_0)\in\mathcal Q$, continuity of $W$ gives $\Psi_{j_0}(x_0,t_0,x_0+\varepsilon,t_0)\ge\Delta-\Delta/8-o(1)\ge\Delta/2$ for small $\varepsilon$, so $\sup\Psi\ge\Delta/2$. Because $U$ and $W$ grow sublinearly while $\psi$ grows linearly, $\Psi_j\to-\infty$ as $x\to\infty$ or $z\to\infty$. The supremum is therefore attained at some $(j,\hat x,\hat t,\hat z,\hat s)$ inside a compact set $S$ depending on $\beta$ but independent of $\varepsilon$ and $\delta$. Let $S'$ denote the set of points within wealth distance one of $S$, let $M_S$ bound $|U|$ and $|W|$ on $S'$, let $\omega$ be a common modulus of continuity for $U$ and $W$ on $S'$, restrict $\varepsilon\le1$, and fix $j$ at the maximizing index.

Step 2 (localization). Because $\Psi_j\ge\Delta/2>0$ at the maximizer, $(\hat t-\hat s)^2/\delta^2\le2M_S$, so $|\hat t-\hat s|\le C\delta$. The moving limit $g$ is Lipschitz with constant $L=\hat r\nu$, giving $|g(\hat t)-g(\hat s)|\le LC\delta$. Choose $\delta\le\varepsilon/(4LC+4)$ so that $LC\delta\le\varepsilon/4$. Then $\hat x+\varepsilon\ge g(\hat t)+\varepsilon\ge g(\hat s)$, placing $(\hat x+\varepsilon,\hat s)\in\mathcal Q$. Comparing $\Psi_j(\hat x,\hat t,\hat z,\hat s)\ge\Psi_j(\hat x,\hat t,\hat x+\varepsilon,\hat s)$ with $d=\hat z-\hat x-\varepsilon$ gives
\[
\frac{d^2}{\varepsilon^2}\ \le\ W_j(\hat x+\varepsilon,\hat s)-W_j(\hat z,\hat s)\ \le\ \omega(|d|),
\]
because both points belong to $S'$. Boundedness of the right-hand side yields $|d|\le C\varepsilon$, which in turn forces $\omega(|d|)\to0$ and hence $d/\varepsilon\to0$ as $\varepsilon\to0$, uniformly in $\delta$. Choosing $\varepsilon$ small enough that $|d|\le\varepsilon/4$ guarantees $\hat z\ge g(\hat t)+\varepsilon-|d|\ge g(\hat s)+\varepsilon/2>g(\hat s)$, placing $(\hat z,\hat s)$ strictly inside $\mathcal Q^\circ$, where the supersolution inequality holds.

Step 3 (the terminal date). Fix such an $\varepsilon$. If $\hat t=T$ or $\hat s=T$ along a sequence with $\delta\to0$, then $|\hat x-\hat z|\le2\varepsilon$ and $|\hat t-\hat s|\to0$, so uniform continuity on $S$ and $U(\cdot,T)\le W(\cdot,T)$ imply $U_j(\hat x,\hat t)-W_j(\hat z,\hat s)\le\omega(2\varepsilon)+o(1)$. Because $U_j(\hat x,\hat t)-W_j(\hat z,\hat s)\ge\Psi_j\ge\Delta/2$, this is impossible once $\omega(2\varepsilon)<\Delta/4$. Shrinking $\varepsilon$ if necessary ensures $\hat t,\hat s<T$ for all sufficiently small $\delta$.

Step 4 (the two inequalities). Subtracting the penalty terms at fixed $(\hat z,\hat s)$ gives a local maximum of $U_j$ relative to $\mathcal Q$ at $(\hat x,\hat t)$, with test-function derivatives $p_1=-2d/\varepsilon^2+\beta e^{\Gamma(T-\hat t)}$ in wealth and $2(\hat t-\hat s)/\delta^2-\beta\Gamma e^{\Gamma(T-\hat t)}\psi(\hat x)$ in time. Adding the penalty terms at fixed $(\hat x,\hat t)$ gives a local minimum of $W_j$ relative to $\mathcal Q$ at $(\hat z,\hat s)\in\mathcal Q^\circ$, with derivatives $p_2=-2d/\varepsilon^2$ in wealth and $2(\hat t-\hat s)/\delta^2$ in time. Writing $\mu_1=e^{-R(\hat t)}p_1$ and $\mu_2=e^{-R(\hat s)}p_2$ for the corresponding marginal values in current consumption units, the subsolution and supersolution inequalities read
\begin{align*}
-\tfrac{2(\hat t-\hat s)}{\delta^2}+\beta\Gamma e^{\Gamma(T-\hat t)}\psi(\hat x)+\rho U_j(\hat x,\hat t)-\tilde H(\mu_1)-y_j\mu_1-\lambda_j\big(U_{-j}(\hat x,\hat t)-U_j(\hat x,\hat t)\big)&\le0,\\
-\tfrac{2(\hat t-\hat s)}{\delta^2}+\rho W_j(\hat z,\hat s)-\tilde H(\mu_2)-y_j\mu_2-\lambda_j\big(W_{-j}(\hat z,\hat s)-W_j(\hat z,\hat s)\big)&\ge0.
\end{align*}
The second inequality forces $\tilde H(\mu_2)<\infty$. Subtracting yields
\[
\rho\big(U_j(\hat x,\hat t)-W_j(\hat z,\hat s)\big)\ \le\ -\beta\Gamma e^{\Gamma(T-\hat t)}\psi(\hat x)+\big[\tilde H(\mu_1)-\tilde H(\mu_2)\big]+y_j\big(\mu_1-\mu_2\big)+\Lambda,
\]
where $\Lambda=\lambda_j\big[(U_{-j}(\hat x,\hat t)-W_{-j}(\hat z,\hat s))-(U_j(\hat x,\hat t)-W_j(\hat z,\hat s))\big]$.

Step 5 (bounding each term). Decompose $\mu_1-\mu_2=e^{-R(\hat t)}\beta e^{\Gamma(T-\hat t)}+p_2\big(e^{-R(\hat t)}-e^{-R(\hat s)}\big)$. The first term is at least $\beta e^{-\hat rT}$. In the second, $|p_2|\le2C/\varepsilon$ by Step 2 and $|e^{-R(\hat t)}-e^{-R(\hat s)}|\le e^{\hat rT}\hat rC\delta$, so the second term vanishes as $\delta\to0$ at fixed $\varepsilon$. Hence $\mu_1\ge\mu_2$ for small $\delta$, and monotonicity of $\tilde H$ gives $\tilde H(\mu_1)\le\tilde H(\mu_2)$, replacing the Lipschitz Hamiltonian condition of standard proofs despite unbounded consumption. Similarly, $y_j(\mu_1-\mu_2)\le y_2e^{\hat rT}\beta e^{\Gamma(T-\hat t)}+o(1)$ as $\delta\to0$; because $\psi\ge1$ and $\Gamma=1+y_2e^{\hat rT}$, the penalty and income terms sum to at most $-\beta e^{\Gamma(T-\hat t)}+o(1)$. Finally, because the penalty terms are independent of the income state, $\Psi_{-j}\le\Psi_j$ at the maximizer implies $\Lambda\le0$: exogenous income switches assist rather than hinder the comparison. Letting $\delta\to0$ makes the right-hand side at most $o(1)$ while the left-hand side stays at least $\rho\Delta/2$, a contradiction proving $U\le W$.
\end{proof}

Three structural features of the household problem make the comparison proof go through. First, the inward shift places the supersolution evaluation strictly in the interior, matching the state constraint. Second, income switches are cooperative, entering the opposing state's equation with positive weight so the comparison can be evaluated at the state of maximal gap. Third, monotonicity of $\tilde H$ eliminates any need for continuity or Lipschitz bounds on the Hamiltonian even where it diverges at nonpositive marginal values. Measuring wealth at date-zero prices converts discontinuous interest rates into a Lipschitz moving boundary that the inward shift absorbs in Step 2.

\begin{corollary}[Uniqueness]\label{cor:cviscunique}
For a bounded measurable rate path and a continuous terminal value $v_\infty$ that grows less than linearly, equation (12) with state-constraint condition (15) and terminal condition (17) of \citet{achdou2022income} has at most one constrained viscosity solution that grows less than linearly in wealth.
\end{corollary}

\begin{proof}
If $V$ and $V'$ are two such solutions, the corresponding deflated functions $W$ and $W'$ lie in $\mathcal G$ and are each both subsolutions and supersolutions of~\eqref{eq:hjbx}; applying Theorem~\ref{thm:comparison} twice yields $W\le W'$ and $W'\le W$.
\end{proof}

\begin{lemma}[The value function]\label{lem:vvisc}
Suppose that Assumption~\ref{as:primitives} holds and $r\in\K$. The value function $v$ of the household problem is continuous on $[\ua,\infty)\times[0,T]$, grows less than linearly in wealth, and is a constrained viscosity solution of equation (12) with state-constraint condition (15) of \citet{achdou2022income} and $v(\cdot,T)=v_\infty$.
\end{lemma}

The proof tracks a single household starting from an arbitrary state $(a,j)$ at date $t$. Because the arguments of Appendix~\ref{sec:proofs} operate household by household, they apply directly here: the household admits a unique optimal plan $c^*$ (Lemma~\ref{lem:household}), its wealth stays below a bound $\bar A$ depending only on $a$, and~\eqref{eq:upper} bounds its consumption below a constant $\bar c$ depending only on $a$ because $m_r$ and $H_{j,r}$ are bounded on $\K$. Let $v_j(a,t)$ denote this value function and $\omega_\infty$ a modulus of continuity of $v_\infty$ on $[\ua,\bar A]$. Continuity of $v_\infty$ on $[\ua,\infty)$ holds because concavity gives continuity on $(\ua,\infty)$, while the stationary reflection argument of Step 2 below yields $v_{\infty,j}(a)\ge v_{\infty,j}(a+\Delta)-u'(y_1+r_\infty\ua)\Delta$ (using $\rho>r_\infty$ and the absence of a terminal value). Likewise, Lemma~\ref{lem:stability} never relies on the mean of $G_0$ and applies directly to a household starting from any given state.

\begin{proof}
The proof proceeds in five steps: sublinear growth (Step 1), uniform continuity in wealth (Step 2), the dynamic programming principle (Step 3), continuity in time (Step 4), and the subsolution and supersolution inequalities (Step 5).

Step 1 (growth). From below, $v_j(a,t)\ge v_j(\ua,t)$, and consuming disposable income $y_{j(s)}+r(s)\ua\ge\underline z$ through date $T$ followed by $v_\infty(\ua)$ yields a finite constant lower bound. From above, Step 1 of the proof of Lemma~\ref{lem:bounds_eis} bounds $v_j(a,t)$ by the value of a no-income household with wealth $a+H_{j,r}(t)$, which equals a constant times $(a+H)^{1-\gamma}$ for $\gamma<1$, a constant plus $\rho^{-1}\log(a+H)$ for $\gamma=1$, and zero for $\gamma>1$. Because human wealth is uniformly bounded on $\K$, $v$ grows sublinearly in wealth with any exponent $\vartheta\in(\max\{0,1-\gamma\},1)$.

Step 2 (continuity in wealth). Fix $A$, a date $t$, an income state $j$, wealth $a\in[\ua,A]$, and $\Delta\in(0,1]$, and let $c^\Delta$ be the optimal plan from $(a+\Delta,j)$ at date $t$, generating wealth $a^\Delta$. Applying the reflection method of Step 4 of the proof of Lemma~\ref{lem:stability} from date $t$, set $x^\Delta(s)=e^{-R(t,s)}a^\Delta(s)$ and $g_t(s)=e^{-R(t,s)}\ua$. Following $c^\Delta$ from $a$ produces deflated wealth $x^\Delta-\Delta$. Define the regulator $\ell(s)=\sup_{t\le\sigma\le s}\big(g_t(\sigma)-x^\Delta(\sigma)+\Delta\big)^+\le\Delta$ (since $x^\Delta\ge g_t$) and set $\tilde x=x^\Delta-\Delta+\ell\ge g_t$. Because $\ell$ is nondecreasing, adapted, and Lipschitz, and $\tilde x=g_t$ at almost every date where $\ell$ increases, the plan $\tilde c=c^\Delta-e^{R(t,\cdot)}\dot\ell$ generates deflated wealth $\tilde x$ and is therefore feasible from $a$. It differs from $c^\Delta$ solely at the borrowing limit, where it consumes disposable income at least $\underline z$, so $\tilde c\ge0$ and concavity implies $u(c^\Delta)-u(\tilde c)\le u'(\underline z)(c^\Delta-\tilde c)$. Because the flow utility loss is at most $u'(\underline z)\int_t^Te^{R(t,s)}\,d\ell(s)\le u'(\underline z)e^{\hat rT}\Delta$ and terminal wealth differs by at most $e^{R(t,T)}|\ell(T)-\Delta|\le e^{\hat rT}\Delta$,
\[
v_j(a,t)\ \ge\ v_j(a+\Delta,t)-u'(\underline z)\,e^{\hat rT}\Delta-\omega_\infty\big(e^{\hat rT}\Delta \big).
\]
Monotonicity of $v_j$ in wealth therefore gives $|v_j(a+\Delta,t)-v_j(a,t)|\le\kappa(\Delta)=u'(\underline z)e^{\hat rT}\Delta+\omega_\infty(e^{\hat rT}\Delta)$ for all $a\in[\ua,A]$ and all $t$, with a modulus $\kappa$ depending on $r$ only through $\K$.

Step 3 (dynamic programming). Fix $(a,j)$, a date $t$, and $h>0$ with $t+h\le T$. I prove that every feasible plan $c$ on $[t,t+h]$ satisfies
\begin{equation}\label{eq:dpp}
v_j(a,t)\ \ge\ \E\Big[\int_t^{t+h}e^{-\rho(s-t)}u(c)\,ds+e^{-\rho h}v_{j(t+h)}\big(a_c(t+h),t+h\big)\Big],
\end{equation}
with equality at the optimal plan $c^*$. Work on the canonical space of piecewise-constant income paths $\pi$ on $[t,T]$ taking values in $\{1,2\}$, where a plan $c(s,\pi)$ is progressively measurable and depends only on the path up to $s$. Split $\pi$ into $\pi^-$ on $[t,t+h]$ and $\pi^+$ on $[t+h,T]$; by the Markov property, conditional on $\pi^-$, $\pi^+$ has the law of the income chain started from $\pi^-(t+h)$ at date $t+h$.

For the inequality, fix $\eta>0$ and a grid $\ua=b_0<b_1<\dots<b_N$ of mesh at most $\eta$, with $b_N$ exceeding every wealth reachable at $t+h$ from $a$. For each grid point $b_k$ and state $i$, let $c^{k,i}(s,\pi^+)$ be the optimal plan from $(b_k,i)$ at date $t+h$. Define a combined plan from $(a,j)$ at date $t$ that follows $c$ on $[t,t+h]$ and switches to $c^{k,i}$ thereafter, where $i=\pi^-(t+h)$ and $k$ is the largest index satisfying $b_k\le a_c(t+h)$. Because $i$ and $k$ are finite-valued functions of $\pi^-$, the combined plan is progressively measurable. It is feasible because after $t+h$ its wealth exceeds that of $c^{k,i}$ started from $b_k$ by $\big(a_c(t+h)-b_k\big)e^{R(t+h,s)}\ge0$. Conditional on $\pi^-$, its continuation payoff is at least $v_i(b_k,t+h)\ge v_i\big(a_c(t+h),t+h\big)-\kappa(\eta)$ by Step 2. Taking expectations over $\pi^-$ bounds $v_j(a,t)$ below by the right-hand side of~\eqref{eq:dpp} minus $e^{-\rho h}\kappa(\eta)$, and letting $\eta\to0$ establishes~\eqref{eq:dpp}.

For equality at $c^*$, fix $\pi^-$ and set $c^+_{\pi^-}(s,\pi^+)=c^*(s,(\pi^-,\pi^+))$ for $s\ge t+h$. For almost every $\pi^-$, this continuation plan depends only on $\pi^+$ and is feasible from $\big(a^*(t+h),\pi^-(t+h)\big)$, so its payoff—the conditional expectation of the continuation payoff of $c^*$ given $\pi^-$—is at most $v_{\pi^-(t+h)}\big(a^*(t+h),t+h\big)$. Taking expectations over $\pi^-$ gives the reverse of~\eqref{eq:dpp} for $c^*$, proving equality.

Step 4 (continuity in time). Repeating Step 3 shows that for any $T'\ge T$, $v_j(a,t)$ equals the value of the problem on $[t,T']$ with rate path $r$ (extended by $r_\infty$ after $T$) and terminal value $v_\infty$ at $T'$. Because income is a time-homogeneous Markov chain, for $|\tau|<1$ with $t+\tau\in[0,T]$, the problem starting at $t+\tau$ with horizon $T'=T+1+\tau$ coincides with the problem starting at $t$ with horizon $T+1$ under the shifted rate path $r_\tau(s)=r(s+\tau)$. Continuity of translation in $L^1$ implies $r_\tau\to r$ in $L^1(t,T+1)$ and thus weakly star as $\tau\to0$. Applying Steps 3 to 5 of the proof of Lemma~\ref{lem:stability} on $[t,T+1]$ with the same band (which contains $r_\infty$) yields $v_j(a,t+\tau)\to v_j(a,t)$ pointwise in $a$. Equicontinuity in wealth from Step 2 upgrades this to uniform convergence on $[\ua,A]$. Combined with Step 2, $v$ is continuous on $[\ua,\infty)\times[0,T]$, and continuity of $e^R$ makes $w$ continuous on $\mathcal Q$.

Step 5 (the viscosity inequalities). Work in date-zero deflated wealth, where $\dot x=e^{-R(s)}(y_{j(s)}-c)$ has time-continuous coefficients. Fix $j$, $(x_0,t_0)\in\mathcal Q$ with $t_0<T$, and a continuously differentiable test function $\varphi$; shifting by a constant, assume $\varphi(x_0,t_0)=w_j(x_0,t_0)$, and write $\mu=e^{-R(t_0)}\partial_x\varphi(x_0,t_0)$. Along any plan $c$ bounded in $[0,\bar c]$, wealth moves by at most $Ch$ on $[t_0,t_0+h]$, and income stays constant with probability $1-\lambda_jh+o(h)$. Continuity of $w$ and of the derivatives of $\varphi$ yields
\begin{multline}\label{eq:dpp_expand}
\E\big[e^{-\rho h}w_{j(t_0+h)}\big(x(t_0+h),t_0+h\big)\big]=\E\big[\varphi\big(x(t_0+h),t_0+h\big)\big]-\rho h\,w_j+\lambda_jh\big(w_{-j}-w_j\big)\\
+\E\big[(w_j-\varphi)\big(x(t_0+h),t_0+h\big)\big]+o(h),
\end{multline}
where unindexed $w_j$ and $w_{-j}$ are evaluated at $(x_0,t_0)$, together with
\[
\E\big[\varphi\big(x(t_0+h),t_0+h\big)\big]-\varphi(x_0,t_0)=h\,\partial_t\varphi+h\,\mu\,y_j-\mu\,\E\int_{t_0}^{t_0+h}c(s)\,ds+o(h),
\]
with derivatives of $\varphi$ evaluated at $(x_0,t_0)$, using continuity of $e^{-R}$ and $\nabla\varphi$. This expansion highlights the role of date-zero units: in original wealth units the drift contains $r(s)a$, whose average over $[t_0,t_0+h]$ need not converge as $h\to0$ when $r$ is only measurable.

For the subsolution inequality at any $(x_0,t_0)\in\mathcal Q$, suppose $w_j-\varphi$ attains a local maximum relative to $\mathcal Q$ at $(x_0,t_0)$, so the final expectation in~\eqref{eq:dpp_expand} is nonpositive for small $h$. By Step 3, $w_j(x_0,t_0)=\E\big[\int_{t_0}^{t_0+h}e^{-\rho(s-t_0)}u(c^*)\,ds+e^{-\rho h}w_{j(t_0+h)}\big(x^*(t_0+h),t_0+h\big)\big]$, where $c^*$ is feasible from every point of $\mathcal Q$ (including the limit) and bounded by $\bar c$. Combining~\eqref{eq:dpp_expand}, the expansion of $\varphi$, and $u(c)-\mu c\le\tilde H(\mu)$ gives
\begin{align*}
0\ &\le\ \E\int_{t_0}^{t_0+h}\big(u(c^*)-\mu\,c^*\big)\,ds+h\Big(\partial_t\varphi+\mu\,y_j-\rho w_j+\lambda_j(w_{-j}-w_j)\Big)+o(h)\\
&\le\ h\Big(\tilde H(\mu)+\partial_t\varphi+\mu\,y_j-\rho w_j+\lambda_j(w_{-j}-w_j)\Big)+o(h),
\end{align*}
where replacing $e^{-\rho(s-t_0)}$ by one incurs an error of $o(h)$ because $u(c^*)$ is integrable. Dividing by $h$ and letting $h\to0$ yields the subsolution inequality.

For the supersolution inequality at any interior point $(x_0,t_0)\in\mathcal Q^\circ$, suppose $w_j-\varphi$ attains a local minimum relative to $\mathcal Q$ at $(x_0,t_0)$, making the final expectation in~\eqref{eq:dpp_expand} nonnegative for small $h$. Fix any constant consumption level $c\in[0,\bar c]$. Because $x_0>g(t_0)$ and both wealth and the limit evolve continuously, consuming $c$ on $[t_0,t_0+h]$ keeps the household inside $\mathcal Q$ for small $h$. Inequality~\eqref{eq:dpp} gives $w_j(x_0,t_0)\ge\E\big[\int_{t_0}^{t_0+h}e^{-\rho(s-t_0)}u(c)\,ds+e^{-\rho h}w_{j(t_0+h)}\big(x(t_0+h),t_0+h\big)\big]$, whence
\[
0\ \ge\ h\Big(u(c)-\mu\,c+\partial_t\varphi+\mu\,y_j-\rho w_j+\lambda_j(w_{-j}-w_j)\Big)+o(h).
\]
Dividing by $h$, letting $h\to0$, and taking the supremum over $c\ge0$ yields $\rho w_j-\partial_t\varphi-\tilde H(\mu)-\mu\,y_j-\lambda_j(w_{-j}-w_j)\ge0$, proving both the supersolution inequality and finiteness of $\tilde H(\mu)$. At the limit, consuming above disposable income exits $\mathcal Q$, which is why the supersolution inequality is restricted to $\mathcal Q^\circ$.

Finally, the terminal condition $w_j(x,T)=v_\infty\big(e^{R(T)}x\big)$ holds by construction.
\end{proof}

\end{document}